\documentclass[aps,prb,twocolumn,floatfix,showpacs,nofootinbib,groupedaddress,superscriptaddress]{revtex4-2}
\pdfoutput=1
\usepackage[linkcolor=blue,colorlinks=true,breaklinks=true,citecolor=blue,urlcolor=black]{hyperref}
\usepackage[utf8]{inputenc}
\usepackage{graphicx,graphics}  
\usepackage{dcolumn}   
\usepackage{braket}
\usepackage[mathscr]{euscript}
\usepackage{amsbsy}
\usepackage{bm}        
\usepackage{amssymb} 
\usepackage{amsmath}
\newcommand{\fig}[2]{\includegraphics[width=#2]{#1}}
\usepackage{xcolor}
\usepackage[caption=false,labelformat=simple]{subfig}
\usepackage{graphicx}
\usepackage[percent]{overpic}

\usepackage{ulem}
\begin{document}
\title{The structural stability and lattice dynamics of YCo$_5$ and Y(Co$_{1-x}$Cu$_x$)$_5$ alloys}
	\author{Priyanka Sinha}
	\email{sinha@fzu.cz}
	\affiliation{Institute of Physics, Czech Academy of Sciences, Na Slovance 2, 182 00 Prague, Czech Republic.}
	\author{Alexander B. Shick}
	\email{shick@fzu.cz}
	\affiliation{Institute of Physics, Czech Academy of Sciences, Na Slovance 2, 182 00 Prague, Czech Republic.}
    \author{Dominik Legut}
	\email{dominik.legut@matfyz.cuni.cz}

    \affiliation{Charles University, Faculty of Mathematics and Physics
Ke Karlovu 3, 121 16 Praha 2, Czech Republic}%
\affiliation{IT4Innovations, VSB – Technical University of Ostrava, 17. listopadu 2172/15, 708 00 Ostrava, Czech Republic}
	
\date{\today}

\begin{abstract}
Using spin-polarized density functional theory and finite-displacement
phonon calculations, we study the site preference, phase stability, and
lattice dynamics of Cu-substituted YCo$_5$, with particular attention to
the predicted Co($2c$)-driven lattice instability of the parent compound.
Calculations are performed for YCo$_5$, YCo$_4$Cu, YCo$_3$Cu$_2$, and
YCu$_5$. Cu strongly prefers the $2c$ site in the Y plane: in YCo$_4$Cu,
the $2c$ configuration is 85~meV/f.u.\ lower in energy than the $3g$ one,
and the ground state of YCo$_3$Cu$_2$ has both $2c$ sites occupied by Cu.
Cu is nearly nonmagnetic and reduces the magnetization by about
1.7~$\mu_\mathrm{B}$ per Cu atom. All substituted compounds are stable with
respect to the elements, but their mixing energies relative to YCo$_5$ and
YCu$_5$ are positive ($+0.17$ and $+0.28$~eV/f.u.\ for the lowest-energy
YCo$_4$Cu and YCo$_3$Cu$_2$ configurations), indicating a tendency toward
Co/Cu segregation at low temperature. For YCo$_5$ we find an imaginary
phonon branch near the $L$ point dominated by Co($2c$) vibrations. Cu on a
$2c$ site removes this instability and strongly reduces the density of
states at the Fermi level, whereas configurations with Cu only on $3g$
sites remain dynamically unstable. The energetically favored
configurations are thus also the dynamically stable ones, which shows that
the Co($2c$) sublattice controls both the site preference and the lattice
stability of Cu-substituted YCo$_5$.
\end{abstract}

\maketitle

\section{Introduction}
Modern energy and transport technologies, such as electric motors and wind-turbine generators, rely heavily on high-performance permanent magnets. Improving their strength, cost, and stability at elevated temperatures therefore remains a central challenge in materials research~\cite{Gutfleisch2011}. A good permanent magnet combines a high Curie temperature, a large saturation magnetization and, a large uniaxial magnetocrystalline anisotropy. 
Rare-earth--transition-metal intermetallics are highly successful because they combine the high ordering temperatures of the $3d$ sublattice with the strong anisotropy~\cite{Strnat1991,Patrick2019PRM} that arises from the rare-earth $4f$ shell and, in some compounds, from the $3d$ sublattice itself.  

Among these compounds, the CaCu$_5$-type $R$Co$_5$ family plays a central role~\cite{Strnat1967,Strnat1991}. SmCo$_5$ is a classic high-temperature magnet, and the same 1:5 structure forms the Cu-rich cell-boundary phase that gives commercial Sm$_2$(Co,Fe,Cu,Zr)$_{17}$ magnets their high coercivity~\cite{Duerrschnabel2017,Patrick2019JMMM}. YCo$_5$ is one of the natural model systems of this family. Since Y has no $4f$ electrons, both the magnetism and the anisotropy come entirely from the Co $3d$ states. Yet YCo$_5$ shows a remarkably large anisotropy for a $3d$-based material, with $K_1 \approx 7.4$~MJ\,m$^{-3}$ at 4.2~K~\cite{Alameda1981} together with a Curie temperature of about 977~K~\cite{Alameda1981,Franse1988}.

Chemical substitution offers a suitable way to tune the magnetic properties of $R$Co$_5$. Earlier first-principles work found that 3d substituents in YCo$_5$ show a clear site preference~\cite{UEBAYASHI200247}, and coherent-potential calculations for Y(Co,Fe,Cu)$_5$ showed that small amounts of Cu can even enhance the anisotropy, with an effect that depends strongly on which Co site is replaced~\cite{Patrick2019JMMM}. For YCo$_{5-x}$Cu$_x$ itself, experiments show that Cu lowers the magnetization, the anisotropy and the Curie temperature~\cite{TellezBlanco2000}, supercell calculations found that the Co moments remain largely local up to a critical Cu content~\cite{Larson2003JAP,Larson2004JMMM}, and the anisotropy of Y(Co,Fe,Ni,Cu)$_5$ has recently been revisited with full-potential KKR-CPA calculations~\cite{Okumura2023}. What remains unclear is how Cu substitution acts on the lattice dynamics, and in particular on the Co(2c)-driven instability. Cu is an especially interesting test case here: unlike the hole doping considered in Ref.~\cite{Xing2022}, it adds electrons, but it also removes Co atoms from a specific sublattice.

First-principles calculations are well suited to address two questions that underlie
this debate: whether the intermediate compositions are stable against separation into the
end compounds, and which crystallographic site Cu prefers. Gabay \textit{et al.}\cite{Gabay2005MagneticSA}
studied $R$Co$_{5-x}$Cu$_x$ ($R$ = Y, Sm) 
with the all-electron LAPW~\cite{blaha2001wien2k} and the LMTO-ASA~\cite{andersen1994tight} methods 
and found that, in the magnetic state, all intermediate compounds have total energies above the
$R$Co$_5$ + $R$Cu$_5$ mixture, i.e.\ they are unstable against decomposition, with Cu
preferring the $2c$ sites for every $x$. The similarity of the Y and Sm curves indicated that the Sm $4f$ magnetism is not essential. 

What is missing from this picture is the lattice dynamics: a configuration that is
energetically favorable can still be dynamically unstable. For pristine YCo$_5$ an imaginary phonon
mode has been reported and linked to the Co~$2c$ electronic states.\cite{Xing2022}. In this work we
combine both views within the same computational methodology. 
Using density functional theory (DFT) we determine, for
YCo$_5$, YCu$_5$, YCo$_4$Cu and YCo$_3$Cu$_2$, the optimized structures, the formation and mixing
energies, the Cu site preference and the phonon spectra, and we compare the thermodynamic results with
those of Gabay \textit{et al.}\cite{Gabay2005MagneticSA} We show that the $2c$ site governs both the energetics
and the dynamical stability.

The paper is organized as follows. Section II describes the computational methodology used for the total-energy and phonon calculations. In Sec. III, we present the optimized structures, formation enthalpies, and magnetic moments of YCo$_5$, YCu$_5$, YCo$_4$Cu and YCo$_3$Cu$_2$, determine the preferred Cu sites, and examine the stability of the substituted compounds against phase separation into YCo$_5$ and YCu$_5$. Section IV is devoted to the lattice dynamics: we analyze how Cu substitution on the 2c and 3g sites affects the phonon instability of YCo$_5$, and relate this behavior to the electronic density of states. Finally, Sec. V summarizes our main conclusions.

\section{Computational methodology}
All calculations were performed within DFT
as implemented in the \textsc{Quantum ESPRESSO} code~\cite{Giannozzi_2009}. We used scalar-relativistic GBRV ultrasoft
pseudopotentials~\cite{GARRITY2014446} and the generalized-gradient
approximation of Perdew, Burke and Ernzerhof (PBE) for exchange and
correlation. The kinetic-energy cutoffs for the wave functions and the
charge density were 120 and 960~Ry, respectively. The Brillouin zone was sampled with a $\Gamma$-centered $12\times12\times12$ Monkhorst--Pack grid, and Marzari--Vanderbilt cold smearing of 0.02~Ry was applied. The calculations were spin-polarized and
collinear, starting from small ferromagnetic initial moments; Y and Cu
converge to nearly non-magnetic states, and YCu$_5$ is non-magnetic. For each structure, the lattice parameter $a$ and the ratio $c/a$ were optimized, with the atoms kept at their ideal Wyckoff positions. 

Phonons were calculated with the finite-displacement method as
implemented in \textsc{Phonopy}~\cite{phonopy1,phonopy2} from \textsc{Quantum ESPRESSO}. We used
$2\times2\times2$ supercells (48 atoms) for YCo$_5$, YCu$_5$, YCo$_4$Cu
and YCo$_3$Cu$_2$, sampled with a $6\times6\times6$
$k$-point grid. The phonon dispersions were calculated along the
high-symmetry path $\Gamma$--M--K--$\Gamma$--A--L--H--A, and the total and
atom-projected phonon densities of states on a $40\times40\times40$
$\Gamma$-centered $q$-point mesh.
To check convergence with the supercell size, we also calculated the phonon dispersions of using $4\times4\times4$ supercells.  The results agree closely with the $2\times2\times2$ calculations.
\begin{figure}[t]
\centering
\setlength{\tabcolsep}{6pt}
\begin{tabular}{@{}cc@{}}
\begin{overpic}[width=0.22\textwidth]{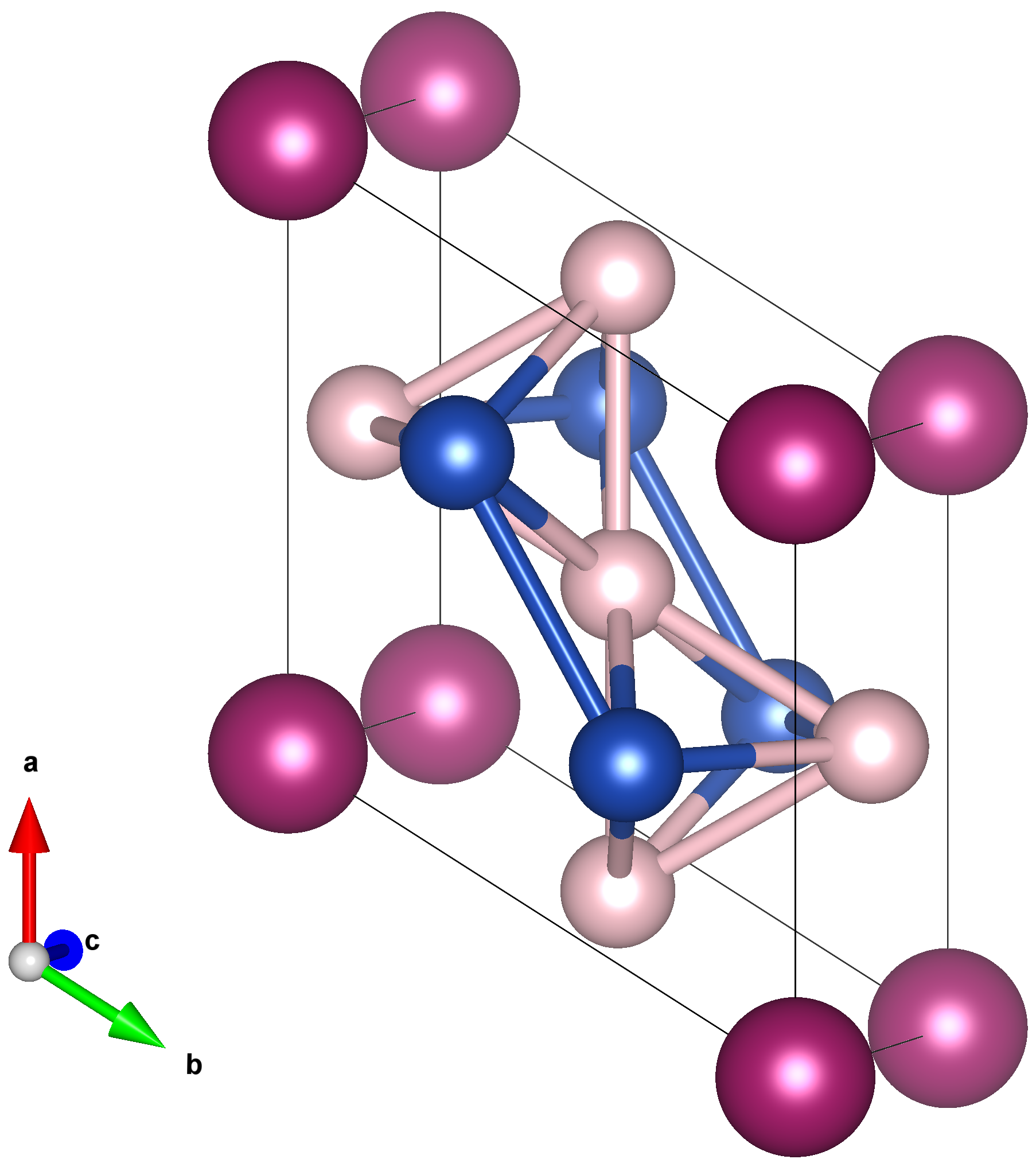}
  \put(2,92){(1)}
\end{overpic} &
\begin{overpic}[width=0.22\textwidth]{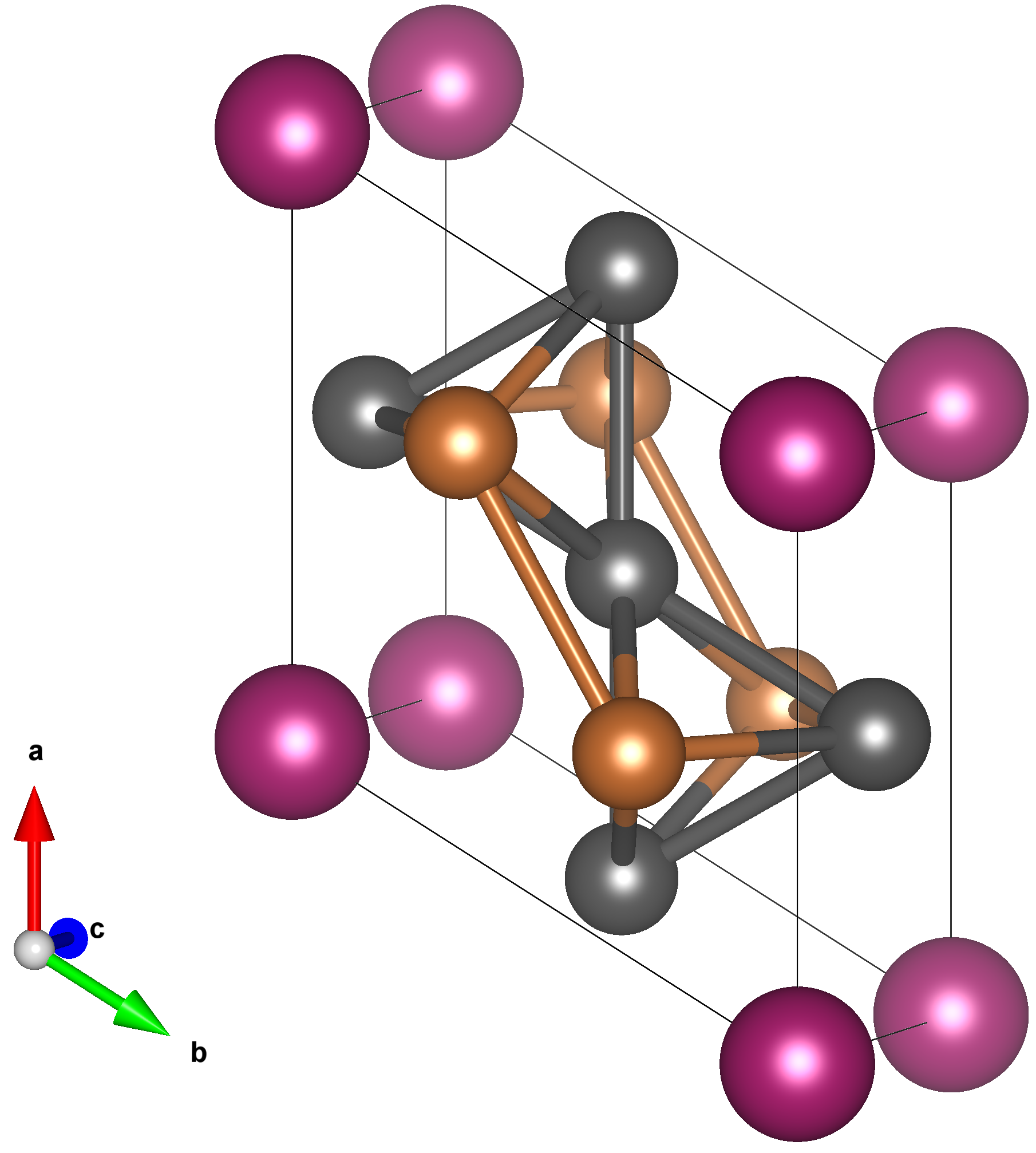}
  \put(2,92){(2)}
\end{overpic} \\
\end{tabular}
\caption{Schematic diagram of the unit cell of (1) YCo$_5$ and (2) YCu$_5$. Purple spheres represent the Y atom. Co (2c) and (3g) are represented by blue and pink, whereas Cu (2c) and (3g) are represented by gold and dark-grey, respectively.}
\label{fig:schematic1}
\end{figure}

\section{Results}
\subsection{Pristine YCo$_5$ and YCu$_5$}

Pristine YCo$_5$ and YCu$_5$ crystallize in the hexagonal CaCu$_5$-type structure with space group $P6/mmm$. The unit cell contains one Y atom on the 1a site [$(0,0,0)$], and five transition-metal atoms (Co or Cu) on two inequivalent Wyckoff positions: two on the 2c site [$(1/3,2/3,0)$ and $(2/3,1/3,0)$], which lie in the Y plane ($z=0$), and three on the 3g site [$(1/2,0,1/2)$, $(0,1/2,1/2)$ and $(1/2,1/2,1/2)$], which form a kagome layer at $z=1/2$. The optimized structural parameters 
are listed in Table~\ref{tab:pristine}. The volume of YCu$_5$ is found 9\% larger than that of YCo$_5$, with both $a$ and $c$ larger (see Table~\ref{tab:pristine}).

The stability of each pristine compound is assessed through the formation enthalpy $H$, defined as~\cite{cryst10060430}
\begin{equation}
H = E - \sum_i \mu_i x_i ,
\label{eq:H}
\end{equation}
where $E$ is the DFT total energy of the compound, $\mu_i$ the chemical
potential of element $i$, i.e.\ the total energy per atom of its elemental ground-state phase (hcp Y, hcp Co and fcc Cu), and $x_i$ is the
number of atoms of element $i$ in the formula unit. The formation enthalpies of YCo$_5$ and YCu$_5$ are $-0.61$ and $-1.21$~eV/f.u., respectively (see Table~\ref{tab:pristine}). Hence, both compounds are found to be stable with respect to decomposition into the pure elements, and YCu$_5$ is about twice as strongly bound as YCo$_5$.

\begin{table}[b]
\caption{Optimized lattice parameter $a$, $c/a$, unit-cell volume, and
formation enthalpy $H$
of YCo$_5$ and YCu$_5$.}
\label{tab:pristine}
\begin{ruledtabular}
\begin{tabular}{lccccc}
System & $a$ (Bohr) & $c/a$ & Vol (\AA$^3$) & $H$ (eV/f.u.) \\
\hline
YCo$_5$ & 9.316 & 0.800 & 83.00 & $-0.61$  \\
YCu$_5$ & 9.540 & 0.811 & 90.36 & $-1.21$  \\
\end{tabular}
\end{ruledtabular}
\end{table}

\begin{table}[t]
\caption{A local analysis of the spin magnetic moments of YCo$_5$ and
YCu$_5$ ($\mu_B$/atom; total in $\mu_B$/cell).}
\label{tab:mom_YCo5}
\begin{ruledtabular}
\begin{tabular}{lcc}
Site & YCo$_5$ & YCu$_5$ \\
\hline
Y            & $-0.19$ & 0.00 \\
Co (2c)      & 1.62    & --   \\
Co (3g)      & 1.63    & --   \\
Cu (2c)      & --      & 0.00 \\
Cu (3g)      & --      & 0.00 \\
Interstitial & $-0.61$ & 0.00 \\
\hline
Total ($\mu_B$/cell) & 7.33 & 0.00 \\
\end{tabular}
\end{ruledtabular}
\end{table}

\begin{figure}[t]
\centering
\setlength{\tabcolsep}{6pt}
\begin{tabular}{@{}cc@{}}
\begin{overpic}[width=0.22\textwidth]{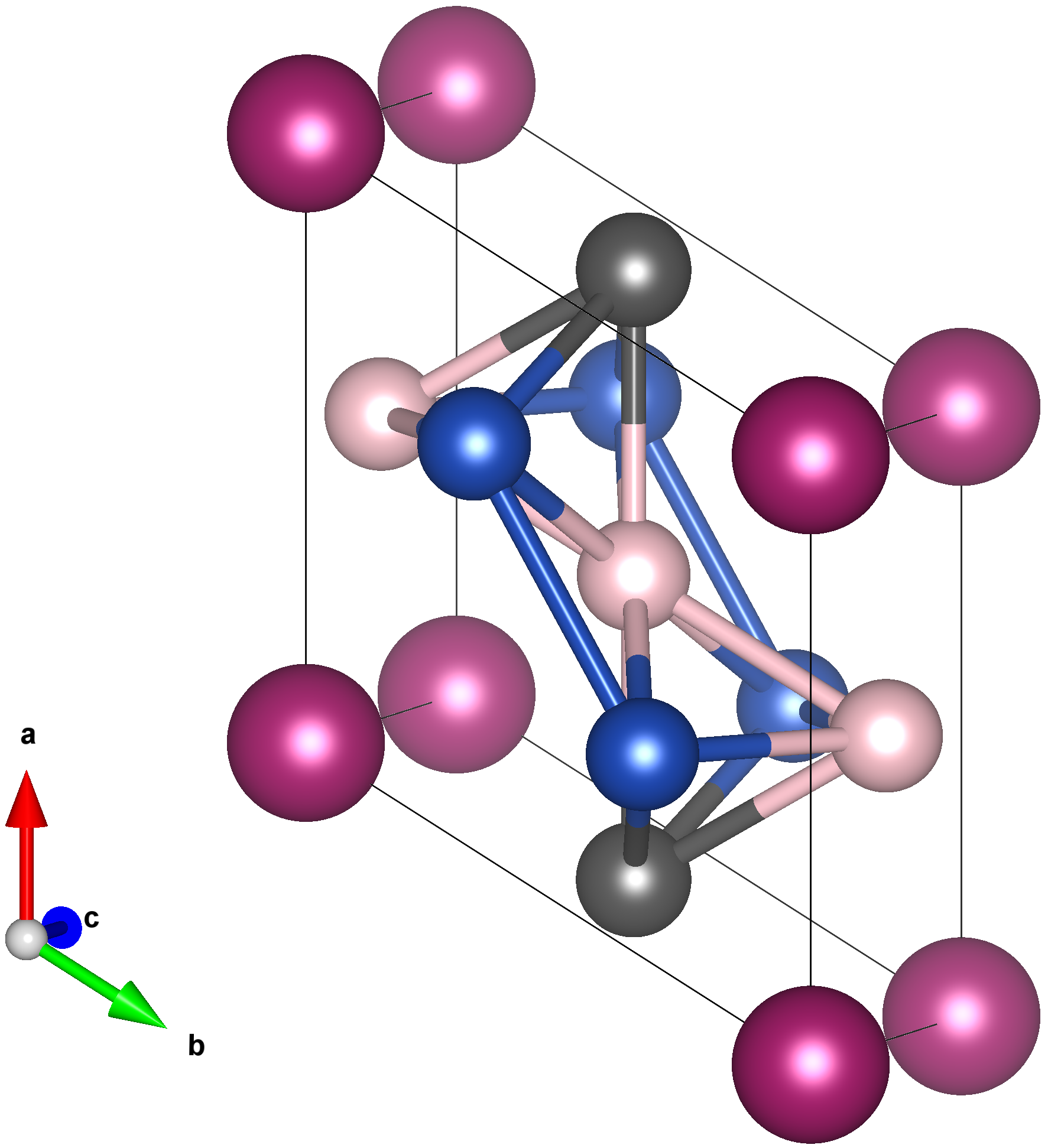}
  \put(2,92){(1)}
\end{overpic} &
\begin{overpic}[width=0.22\textwidth]{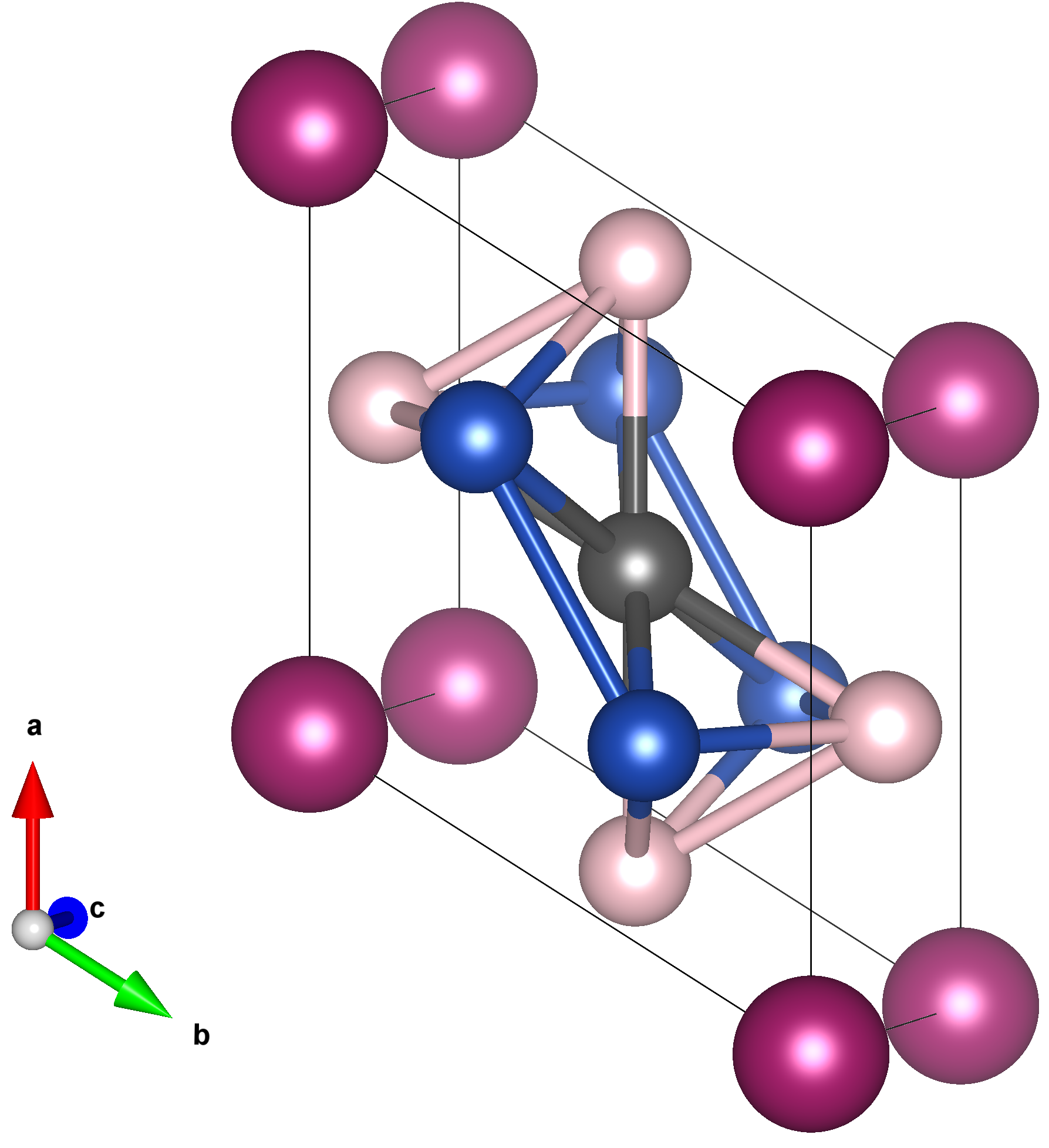}
  \put(2,92){(2)}
\end{overpic} \\[6pt]
\begin{overpic}[width=0.22\textwidth]{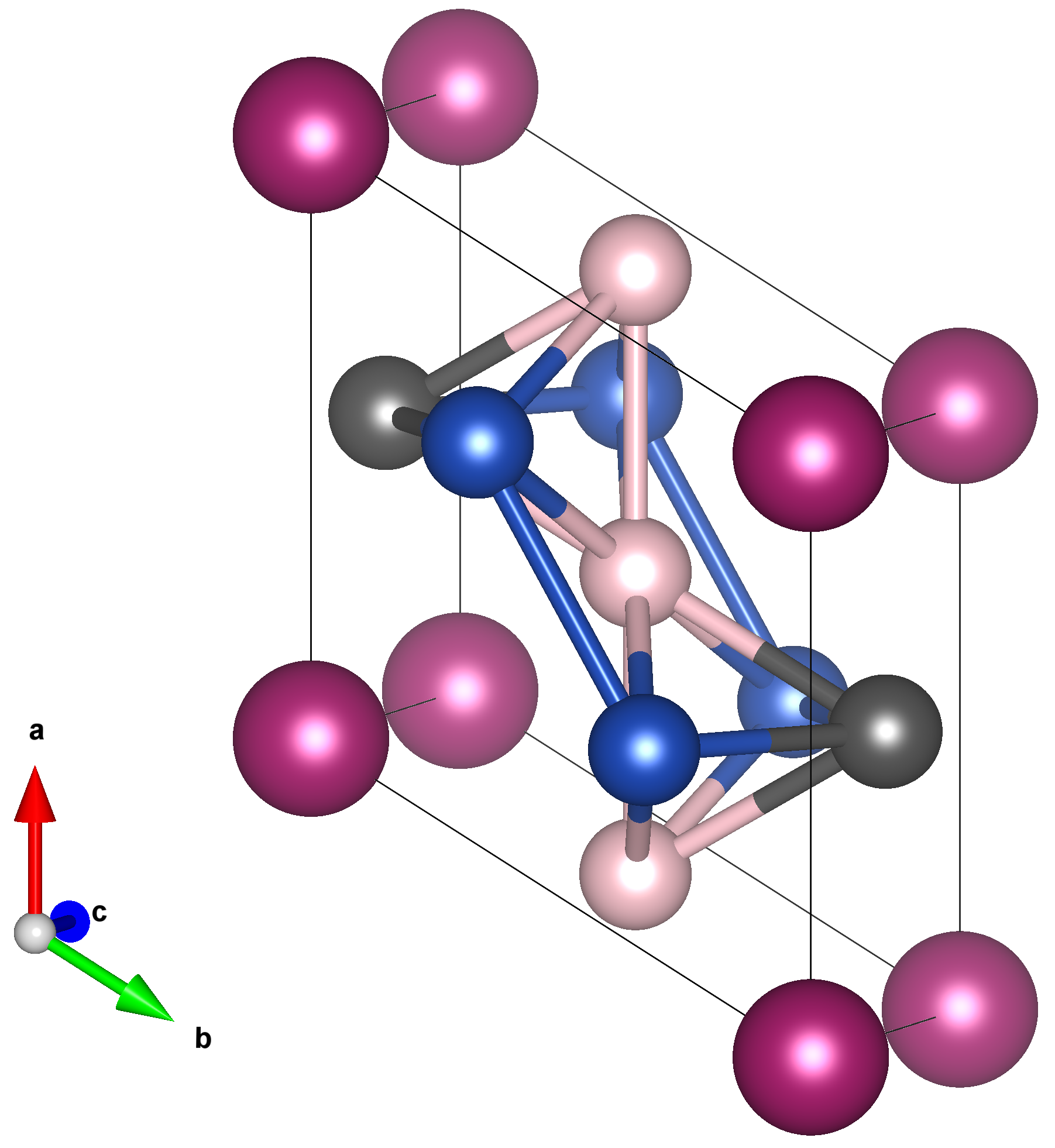}
  \put(2,92){(3)}
\end{overpic} &
\begin{overpic}[width=0.22\textwidth]{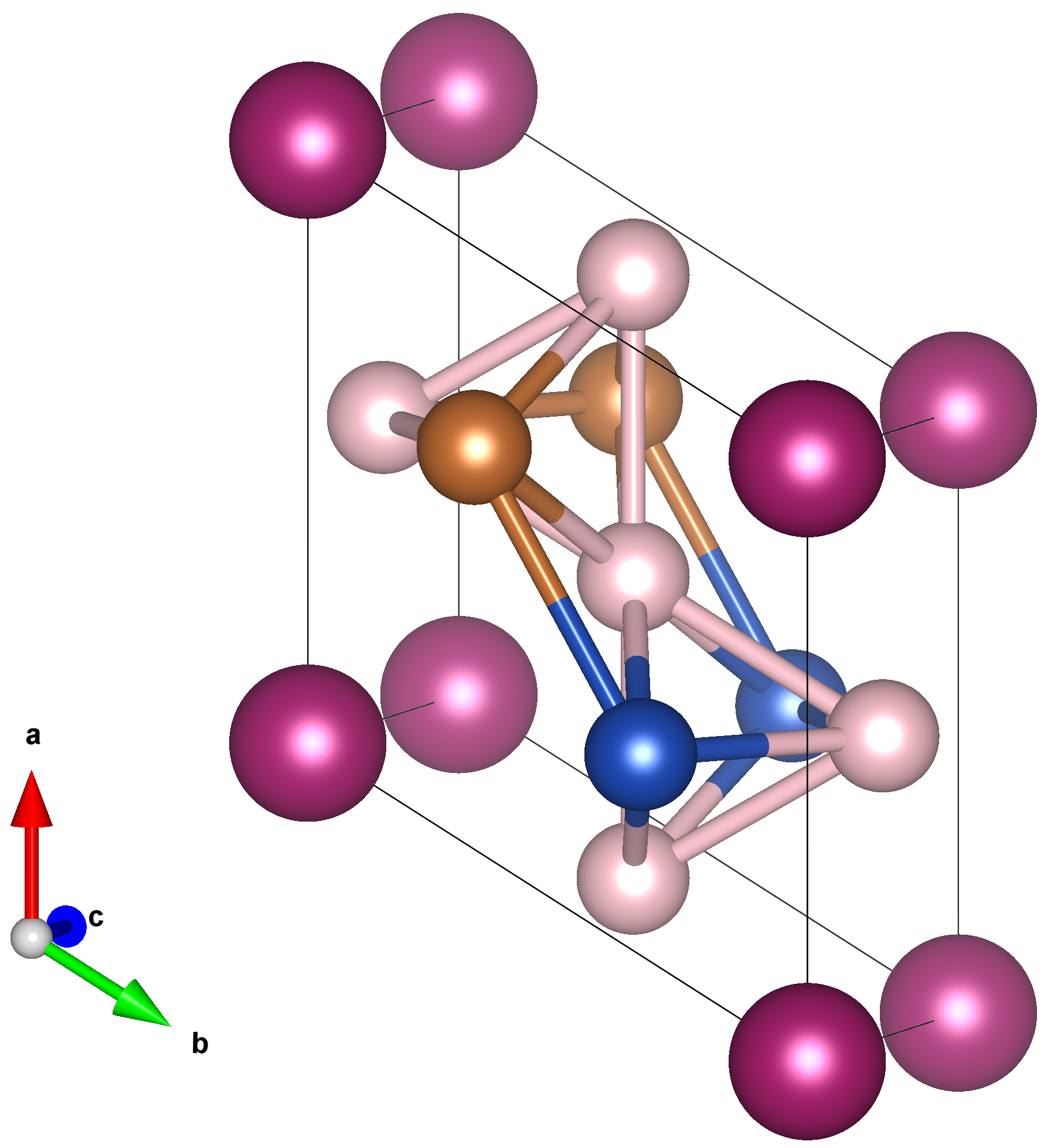}
  \put(2,92){(4)}
\end{overpic} \\
\end{tabular}
\caption{Schematic diagram of the four Cu configurations in the YCo$_4$Cu unit cell. Cases (1), (2) and (3) are crystallographically equivalent. Colours as in Fig.~\ref{fig:schematic1}}
\label{fig:schematic2}
\end{figure}

The total spin moment of YCo$_5$ is found to be 7.33~$\mu_B$/cell (see Table~\ref{tab:mom_YCo5}). The two Co sites (2c and 3g) carry very similar moments, 1.62~$\mu_B$ (2c) and 1.63~$\mu_B$ (3g) respectively.
However, Y shows a small negative moment ($-0.19~\mu_B$) which is antiparallel to Co, as commonly found in Y-Co intermetallics, where the Y 4d states hybridize with the Co 3d states. YCu$_5$, in contrast, is nonmagnetic, with zero moments on all sites (see Table~\ref{tab:mom_YCo5}).

\subsection{YCo$_4$Cu}

Substituting one Co atom by Cu (about 20\% of Co atoms) gives two symmetry-distinct configurations of YCo$_4$Cu, with Cu on either the 2c or the 3g site. Both structures were optimized with respect to the unit-cell volume and the $c/a$ ratio, and the results are listed in Table~\ref{tab:YCo4Cu}.

\begin{table}[t]
\caption{Optimized lattice parameter $a$, $c/a$ ratio, unit-cell volume and 
formation enthalpy $H$
of the two configurations of YCo$_4$Cu.}
\label{tab:YCo4Cu}
\begin{ruledtabular}
\begin{tabular}{lccccc}
System & $a$ (Bohr) & $c/a$ & Vol (\AA$^3$) & $H$ (eV/f.u) \\
\hline
YCo$_4$Cu (3g) & 9.380 & 0.795 & 84.20 & $-0.47$ \\
YCo$_4$Cu (2c) & 9.320 & 0.806 & 83.74 & $-0.56$  \\
\end{tabular}
\end{ruledtabular}
\end{table}

The configuration with Cu on 2c is lower in energy by 0.00624~Ry (85~meV/f.u.), so Cu preferentially occupies the 2c site, in agreement with earlier calculations for 3d substitution in YCo$_5$~\cite{UEBAYASHI200247}. The same preference was found by Gabay \textit{et al.}~\cite{Gabay2005MagneticSA}
in their magnetic LAPW and LMTO-ASA calculations for $R$Co$_{5-x}$Cu$_x$, where Cu occupies
the $2c$ sites for every $x$; since our calculations are also spin polarized and ferromagnetic,
this agreement is expected. The two configurations expand the cell in different directions: Cu on 3g mainly increases $a$ while $c$ stays almost unchanged, whereas Cu on 2c leaves $a$ almost unchanged and increases $c$.

Using Eq.~(\ref{eq:H}), the calculated formation
enthalpies of YCo$_4$Cu are $-0.47$~eV/f.u.\ (3g) and $-0.56$~eV/f.u.\ (2c) (see Table~\ref{tab:YCo4Cu}). Since both are negative, both configurations are stable, and the YCo$_4$Cu (2c) configuration is favored.

\begin{table}[b]
\caption{A local analysis of the spin magnetic moments of YCo$_4$Cu
($\mu_B$/atom; total in $\mu_B$/cell).}
\label{tab:mom_YCo4Cu}
\begin{ruledtabular}
\begin{tabular}{lcc}
Site & YCo$_4$Cu (3g) & YCo$_4$Cu (2c) \\
\hline
Y            & $-0.16$ & $-0.17$ \\
Co (2c)      & 1.53    & 1.46 \\
Co (3g)      & 1.62    & 1.55 \\
Cu (3g)      & 0.06    & -- \\
Cu (2c)      & --      & 0.01 \\
Interstitial & $-0.51$ & $-0.46$ \\
\hline
Total ($\mu_B$/cell) & 5.69 & 5.49 \\
\end{tabular}
\end{ruledtabular}
\end{table}

Substituting one Co with Cu reduces the total moment from 7.33 to 5.69 (3g) and 5.49~$\mu_B$/cell (2c) (see Table~\ref{tab:mom_YCo4Cu}). The reduction,
1.64 and 1.84~$\mu_B$, is larger than the total moment per Co atom in YCo$_5$ (1.47~$\mu_B$): besides removing one Co moment, Cu also reduces the moments of the remaining Co atoms. The average moment per Co decreases from 1.47~$\mu_B$ to 1.42~$\mu_B$ (3g) and 1.37~$\mu_B$ (2c).

\subsection{YCo$_3$Cu$_2$}
Replacing two of the five Co atoms with Cu (about 40\% of the Co atoms) gives $10$ arrangements. Under the symmetry operations of $P6/mmm$, they come in only three distinct configurations: (i) both Cu on 3g [(3g,3g) with multiplicity 3], (ii) one Cu on 2c and one on 3g [(2c,3g) with multiplicity 6], and (iii) both Cu on 2c [(2c,2c) with multiplicity 1]. Moreover, configurations within each group are related by symmetry and have the same total energy.

\begin{table}[t]
\caption{Optimized lattice parameter $a$, $c/a$ ratio, unit-cell volume and
formation enthalpy $H$
of the three configurations of YCo$_3$Cu$_2$.}
\label{tab:YCo3Cu2}
\begin{ruledtabular}
\begin{tabular}{lccccc}
System & $a$ (Bohr) & $c/a$ & Vol (\AA$^3$) & $H$ (eV/f.u.) \\
\hline
(3g,3g) & 9.400 & 0.800 & 85.27 & $-0.33$  \\
(2c,3g) & 9.390 & 0.800 & 85.00 & $-0.50$  \\
(2c,2c) & 9.270 & 0.834 & 85.26 & $-0.57$  \\
\end{tabular}
\end{ruledtabular}
\end{table}
\begin{figure}[t]
\centering
\setlength{\tabcolsep}{6pt}
\begin{tabular}{@{}cc@{}}
\begin{overpic}[width=0.22\textwidth]{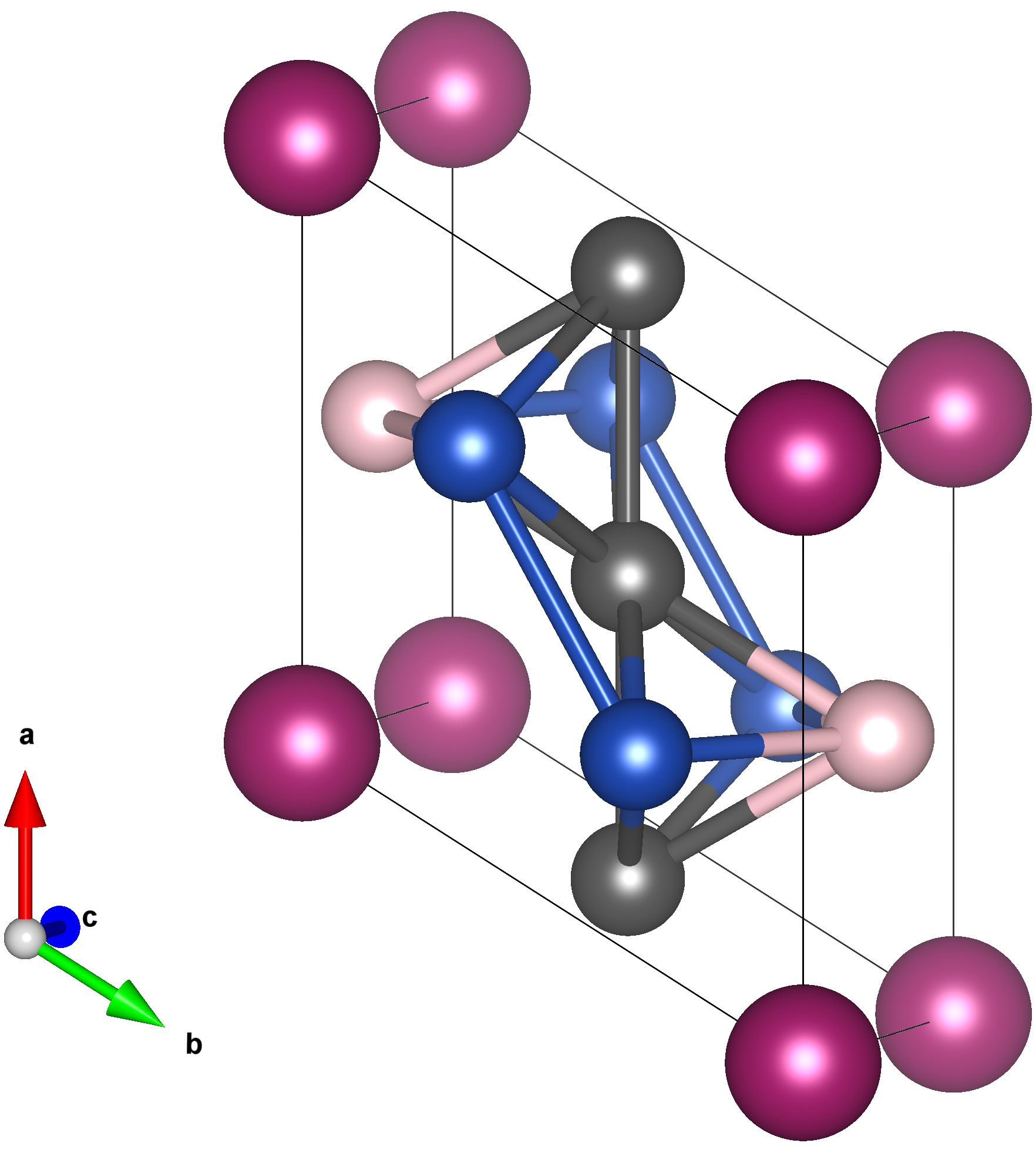}
  \put(2,92){(1)}
\end{overpic} &
\begin{overpic}[width=0.22\textwidth]{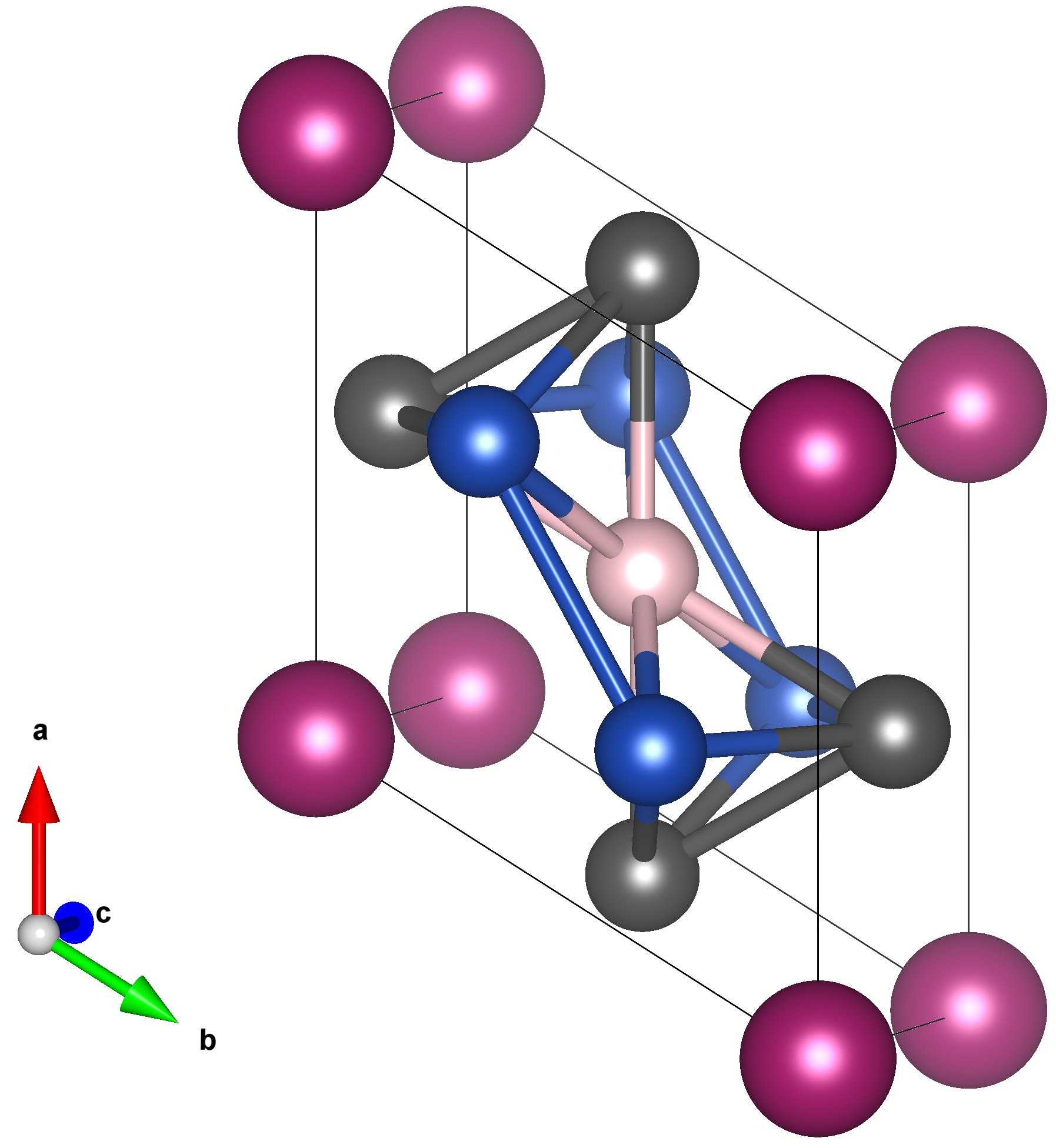}
  \put(2,92){(2)}
\end{overpic} \\[6pt]
\begin{overpic}[width=0.22\textwidth]{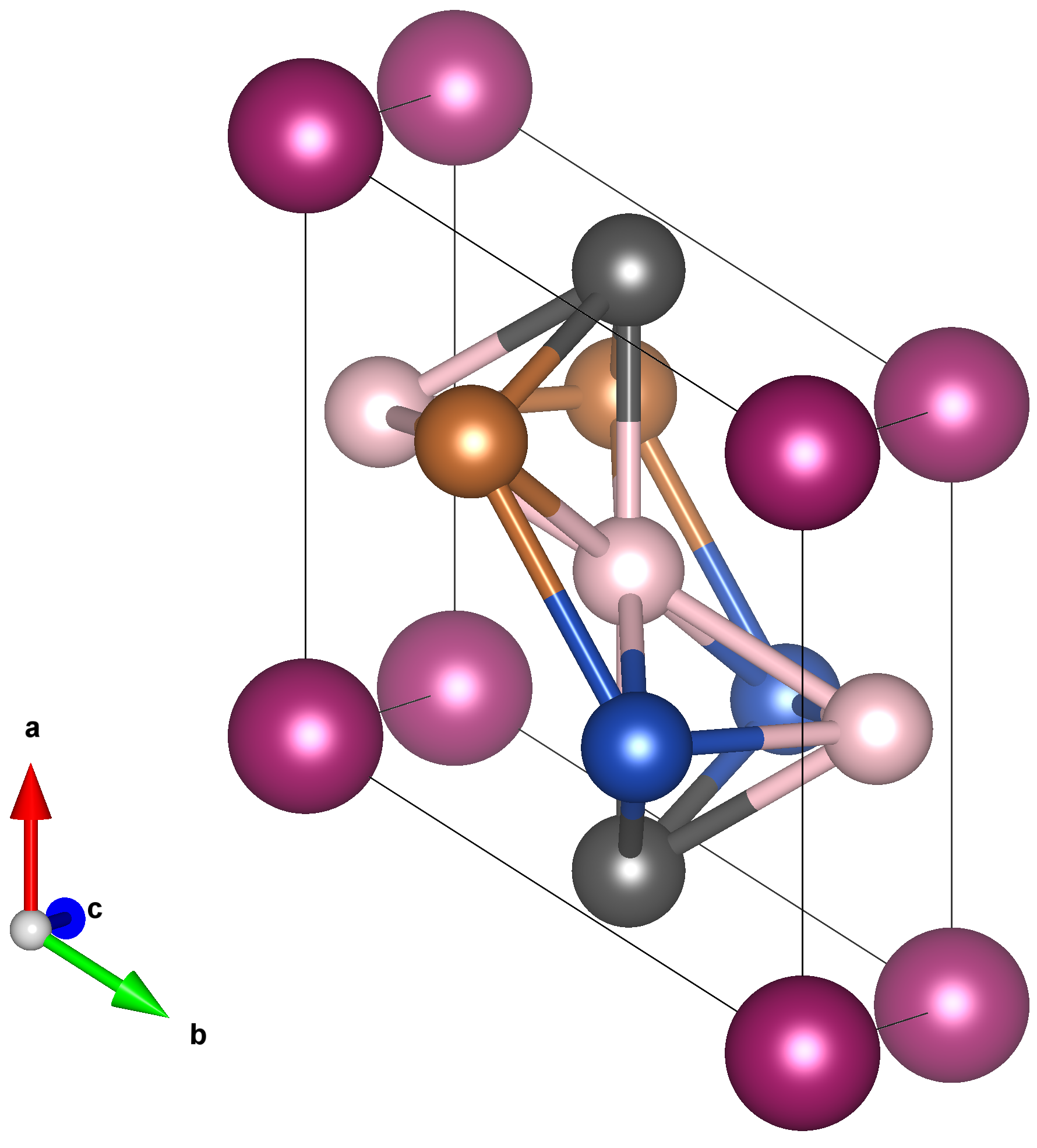}
  \put(2,92){(3)}
\end{overpic} &
\begin{overpic}[width=0.22\textwidth]{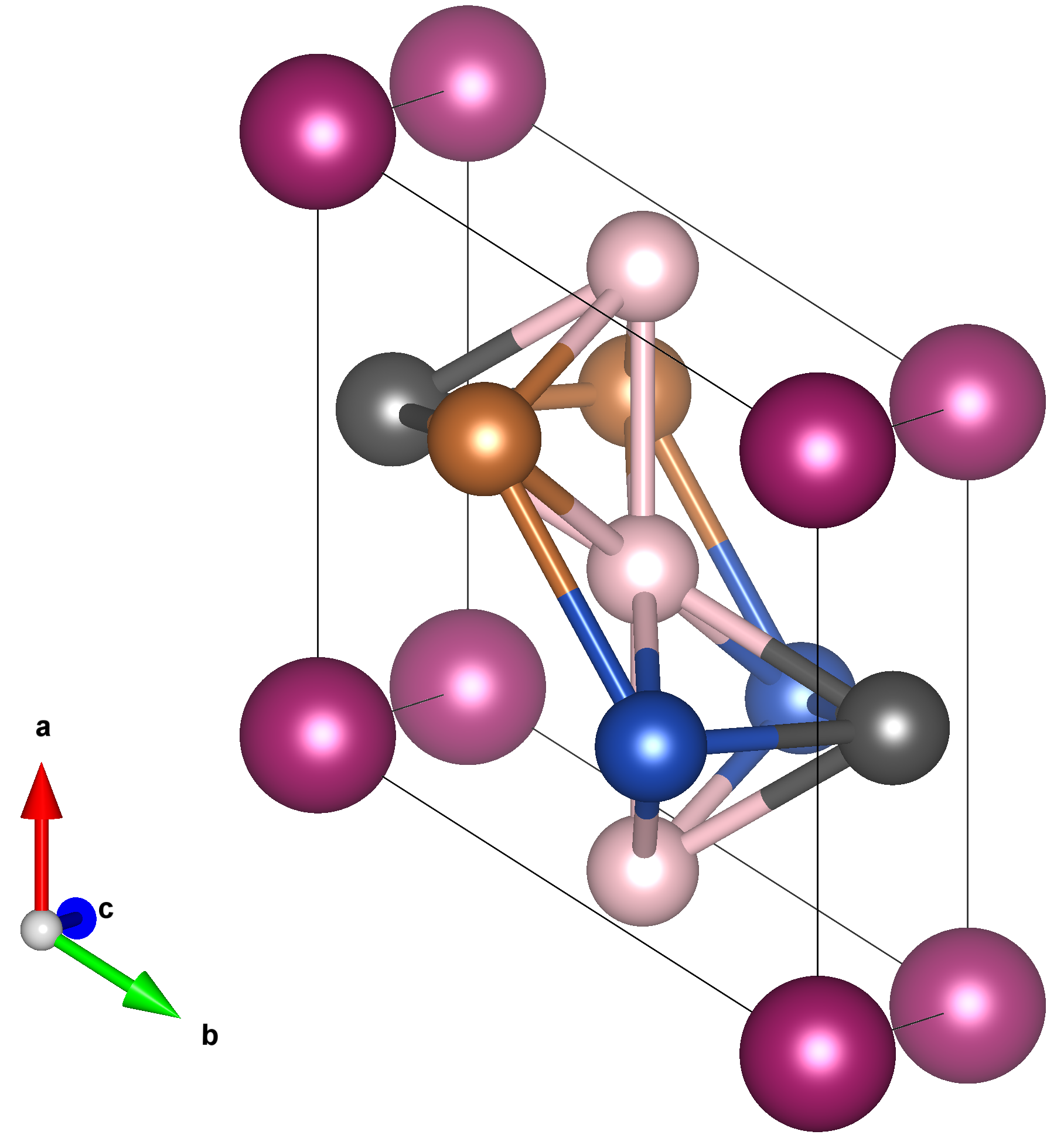}
  \put(2,92){(4)}
\end{overpic} \\[6pt]
\multicolumn{2}{c}{%
\begin{overpic}[width=0.22\textwidth]{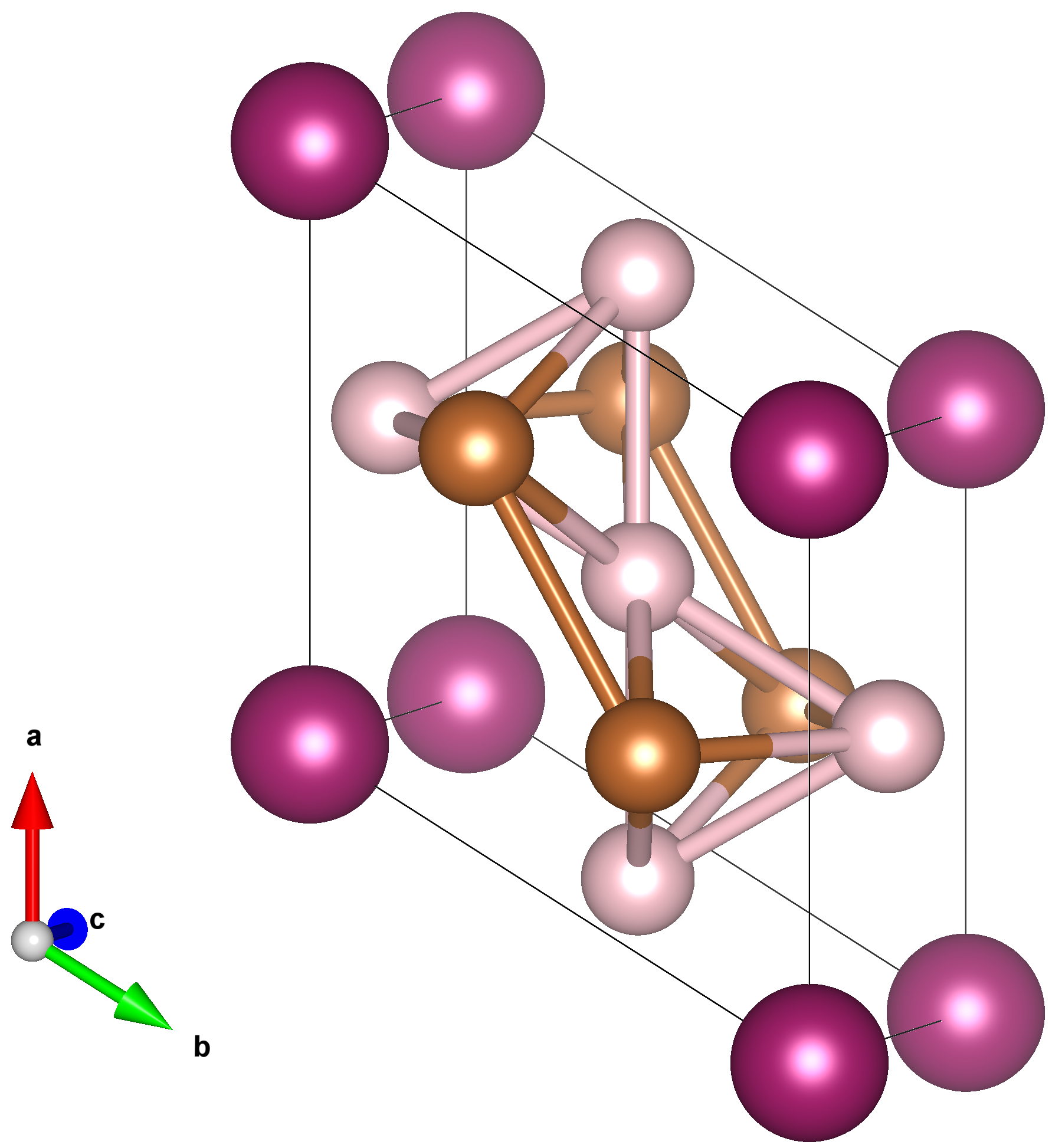}
  \put(2,92){(5)}
\end{overpic}} \\
\end{tabular}
\caption{Schematic of the five Cu configurations in the YCo$_3$Cu$_2$ unit cell: (1), (2) (3g,3g); (3), (4) (2c,3g); and (5) (2c,2c). Cases (1) and (2), and cases (3) and (4), are crystallographically equivalent. Colours as in Fig.~\ref{fig:schematic1}.}
\label{fig:schematic3}
\end{figure}

The three configurations have nearly the same volume,
85.0--85.3~\AA$^3$ (Table~\ref{tab:YCo3Cu2}), 2.5--2.7\% larger than
YCo$_5$, but the cell shape depends strongly on the Cu sites, as in
YCo$_4$Cu. Cu on 3g expands the basal plane ($a=9.400$~Bohr, $c/a=0.800$
for (3g,3g)), whereas Cu on both 2c sites shrinks it ($a=9.270$~Bohr) and
stretches the cell along $c$, from 3.944 to 4.091~\AA\ ($c/a=0.834$).

The energies follow $E(\text{2c,2c})<E(\text{2c,3g})<E(\text{3g,3g})$, so
Cu again prefers 2c. The gain is not additive: the first Cu moved from 3g
to 2c lowers the energy by 173~meV and the second by only 66~meV, giving
239~meV in total compared with 170~meV for twice the YCo$_4$Cu value.

The formation enthalpies obtained from Eq.~(\ref{eq:H}) are $-0.33$
(3g,3g), $-0.50$ (2c,3g) and $-0.57$~eV/f.u.\ (2c,2c)
(Table~\ref{tab:YCo3Cu2}). All are negative, and they follow the same
order as the total energies, because all three configurations have the
same composition. The formation enthalpy of the most stable (2c,2c)
configuration is almost equal to that of YCo$_4$Cu (2c) and less negative
than that of YCo$_5$, even though YCu$_5$ is much more strongly bound.

\begin{table}[b]
\caption{A local analysis of the spin magnetic moments of YCo$_3$Cu$_2$
($\mu_B$/atom; total in $\mu_B$/cell).}
\label{tab:mom_YCo3Cu2}
\begin{ruledtabular}
\begin{tabular}{lccc}
Site & (3g,3g) & (2c,3g) & (2c,2c) \\
\hline
Y            & $-0.13$ & $-0.13$ & $-0.14$ \\
Co (2c)      & 1.42    & 1.40    & --      \\
Co (3g)      & 1.55    & 1.45    & 1.52    \\
Cu (2c)      & --      & 0.01    & 0.02    \\
Cu (3g)      & 0.02    & 0.05    & --      \\
Interstitial & $-0.39$ & $-0.41$ & $-0.48$ \\
\hline
Total ($\mu_B$/cell) & 3.91 & 3.81 & 3.98 \\
\end{tabular}
\end{ruledtabular}
\end{table}

All three configurations are ferromagnetic, with total moments of
3.81--3.98~$\mu_B$/cell (Table~\ref{tab:mom_YCo3Cu2}). The moment thus
decreases by about 1.7~$\mu_B$ per Cu atom, from 7.33 (YCo$_5$) to about
5.5 (YCo$_4$Cu) and 3.9~$\mu_B$/cell (YCo$_3$Cu$_2$), while Cu remains
essentially non-magnetic (0.01--0.05~$\mu_B$). The configuration
dependence is weak: the (2c,2c) ground state has the largest moment
(3.98~$\mu_B$) and (2c,3g) the smallest (3.81~$\mu_B$).

\subsection{Phase separation}
\begin{table}[t]
\caption{Mixing energy $\Delta E(1)$ for YCo$_4$Cu and $\Delta E(2)$ for YCo$_3$Cu$_2$.}
\label{tab:H_mix}
\begin{ruledtabular}
\begin{tabular}{lcccc}
System &  $\Delta E(1)$ (eV/f.u.) &
$\Delta E(2)$ (eV/f.u.) \\
\hline
YCo$_4$Cu (3g) & $+0.258$ & ---\\
YCo$_4$Cu (2c) & $+0.173$ & ---\\
\hline
YCo$_3$Cu$_2$(3g,3g) & --- & $+0.521$ \\
YCo$_3$Cu$_2$(2c,3g) & --- & $+0.348$ \\
YCo$_3$Cu$_2$(2c,2c) & --- & $+0.282$ \\
\end{tabular}
\end{ruledtabular}
\end{table}

Next, we analyze the stability of YCo$_4$Cu and YCo$_3$Cu$_2$ with respect to separation into the two end pristine compounds. 
Followig Ref.~\cite{Gabay2005MagneticSA}, we define the mixing energy $\Delta E(x)$ as a difference  between
the total energy $E(x)$ of YCo$_{5-x}$Cu$_x$ ($x=1,2$) and the 
weighted sum  of the total energies of the prictine
compounds $E_{\rm mix}$(x) = $\frac{1}{5} [(5-x) \, E_{\rm YCo_5}+x \, E_{\rm YCu_5}]$,   
\begin{align}
\Delta E(x) &= E - E_{\rm mix}(x), \label{eq:mix} 
\end{align}

The results are shown in Table~\ref{tab:H_mix}.
For YCo$_4$Cu, The mixing energies from Eq.~(\ref{eq:mix}) are positive for both configurations, $+0.258$ (3g) and $+0.173$~eV/f.u.\ (2c).
Ordered YCo$_4$Cu is therefore higher in energy than a two-phase mixture of YCo$_5$ and YCu$_5$ with the same composition. The smaller mixing energy of the 2c configuration again shows that Cu prefers the 2c site. 
An important caveat from
Ref.~\cite{Gabay2005MagneticSA} is that the stability depends on the magnetic state. In the paramagnetic state at high temperature, both the
tendency to segregate and the site preference may differ.

For YCo$_3$Cu$_2$, the mixing energies  are positive for all three
configurations (Table~\ref{tab:H_mix}), ranging from
$+0.282$~eV/f.u.\ for (2c,2c) to $+0.521$~eV/f.u.\ for (3g,3g). For
the preferred configuration the mixing energy rises from $+0.173$ ($x=1$)
to $+0.282$~eV/f.u.\ ($x=2$). This increase with $x$ is consistent with the $\Delta E(x)$ curves of
Gabay \textit{et al.}, \cite{Gabay2005MagneticSA}, which rise from $x=0$ to a maximum in intermediate-to-high
$x$ (near $x\approx3$ in their LAPW curve for Y).

A positive mixing energy does not exclude a solid solution at high
temperature. For random Co/Cu occupation at $x=2$, the ideal mixing
entropy $S\approx3.37\,k_B$/f.u. compensates 0.28~eV at
$T\approx970$~K. Although this is only a rough estimate, it suggests that YCo$_{5-x}$Cu$_x$ solid solutions are entropy-stabilized at high
temperature and tend to decompose on cooling. 
\section{Lattice dynamics}
Using DFT and harmonic phonon calculations, 
Xing {\it et al.}~\cite{Xing2022} investigate the structural stability of YCo$_5$. The authors predict that pristine YCo$_5$ is dynamically unstable at 0 K. The soft modes primarily involve in-plane displacements of Co atoms at the 2$c$ sites in the honeycomb layers. Following these displacements breaks the layer’s sixfold rotational symmetry and lowers the total energy. They attribute the instability to strongly antibonding nearest-neighbor Co$_{2c}$–Co$_{2c}$ states near the Fermi level. Structural distortion lifts the relevant orbital degeneracy and reduces this energetically unfavorable antibonding population.

For pristine YCo$_5$, relaxing the structure along the $L$-point instability produces a lower-symmetry $Imma$ phase that is 23.24 meV per formula unit more stable than the hexagonal phase~\cite{Xing2022}. Although the hexagonal $P6/mmm$ structure is observed experimentally for YCo$_5$,
they suggest that low-temperature X-ray diffraction could directly test for the predicted $Imma$ phase.

\subsection{Pristine YCo$_5$}
\begin{figure*}[t]
\centering
\begin{tabular}{@{}cccc@{}}
\fig{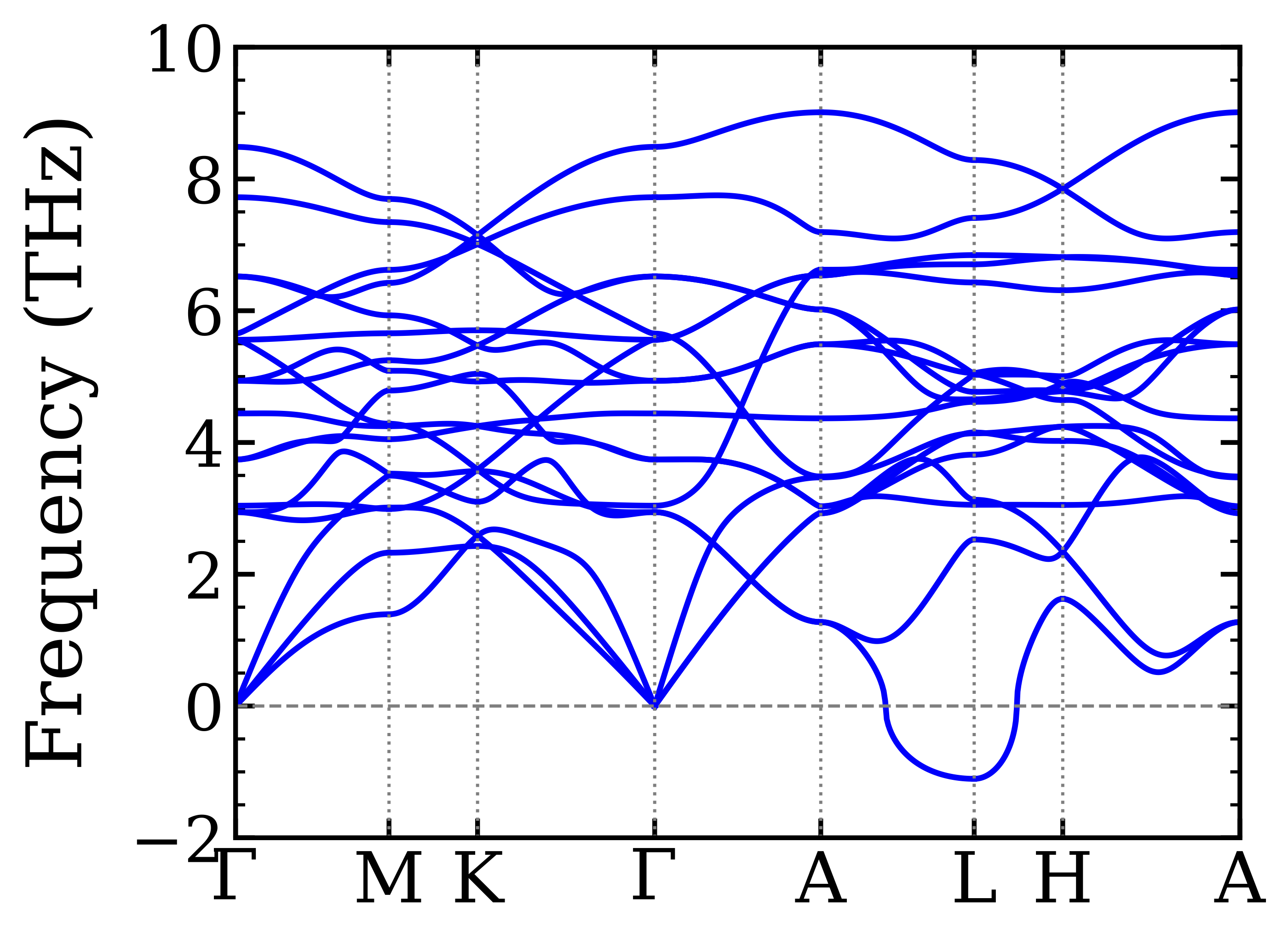}{0.33\textwidth} &
\fig{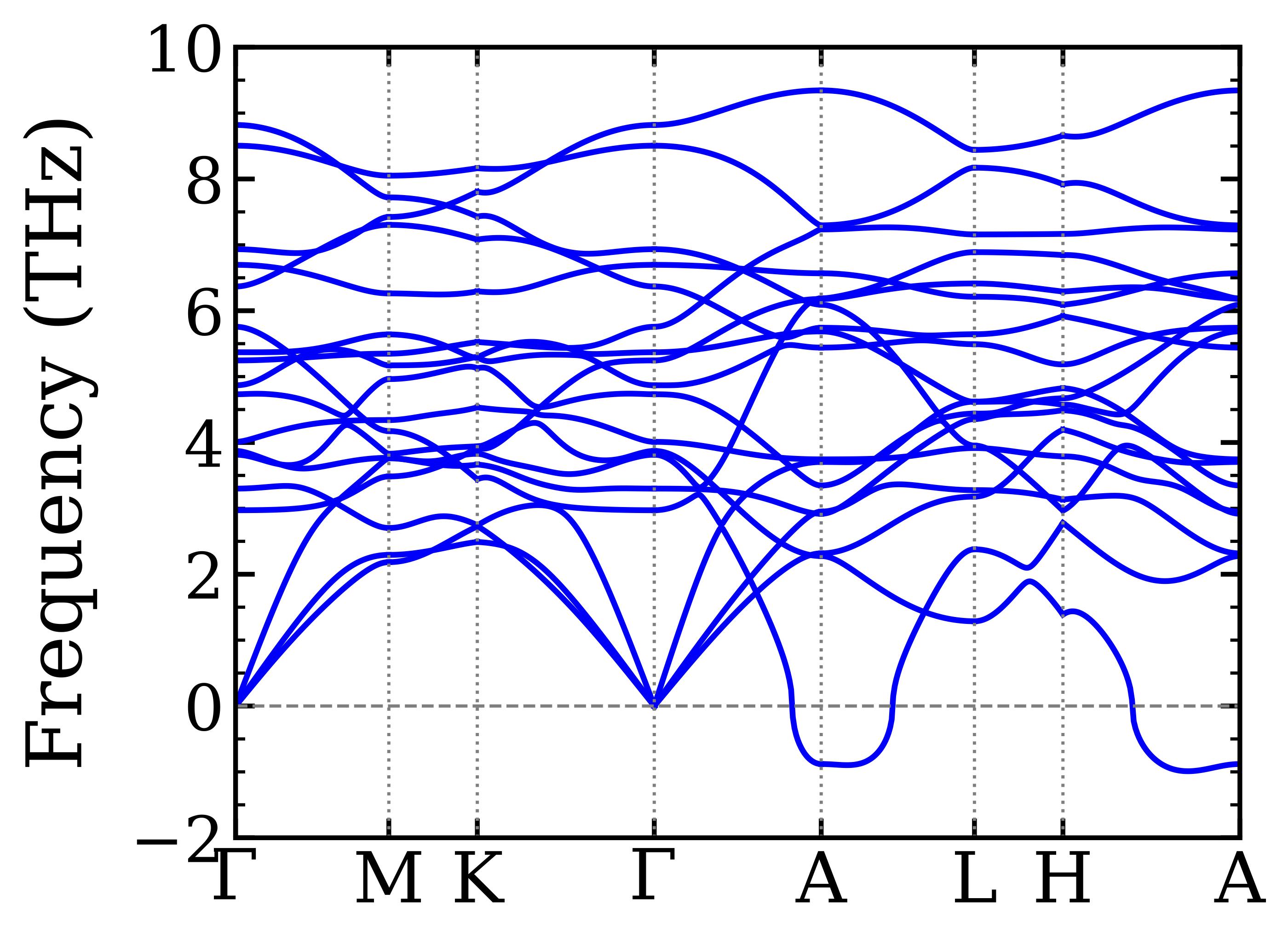}{0.33\textwidth} &
\fig{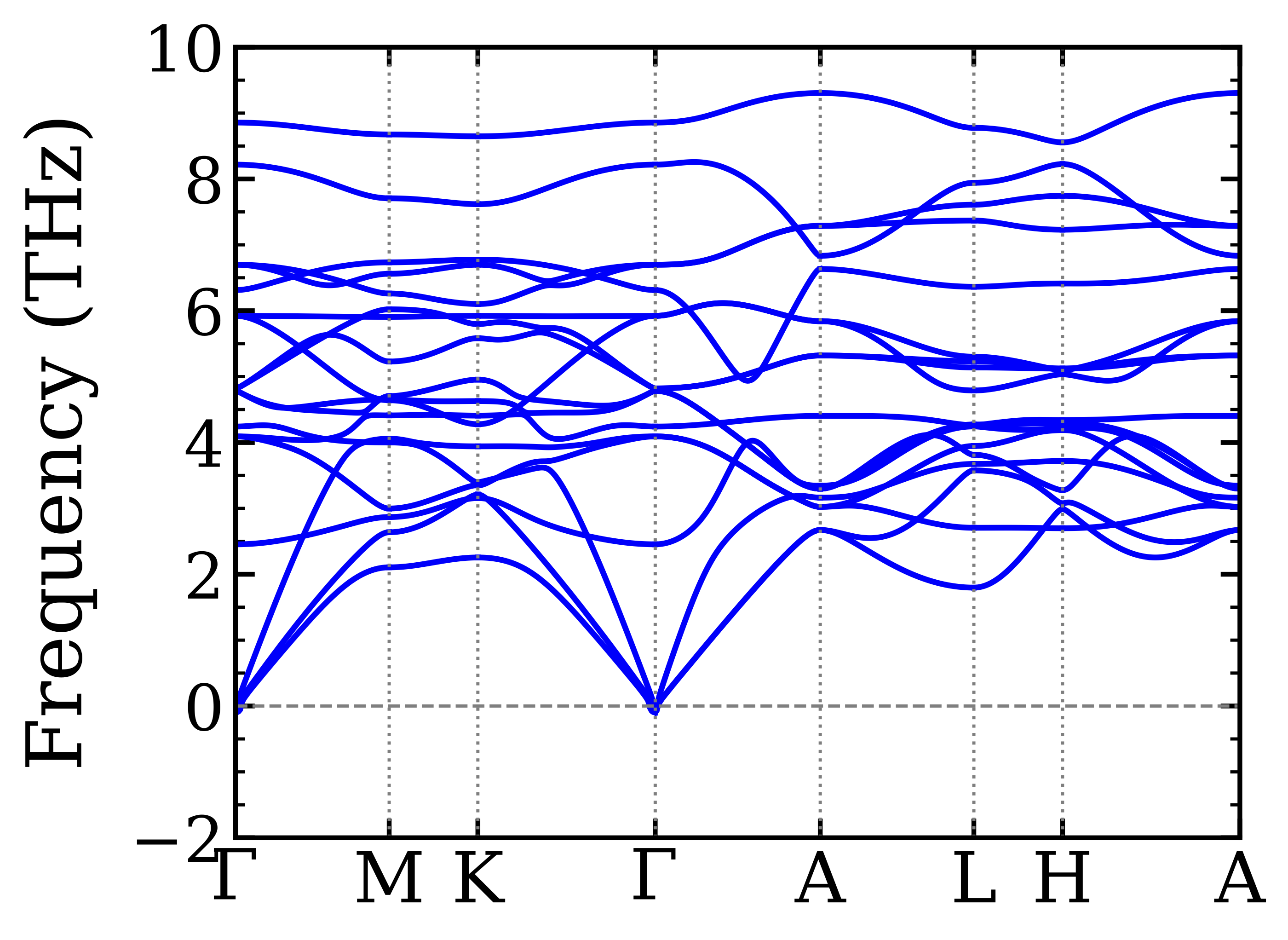}{0.33\textwidth} \\
\fig{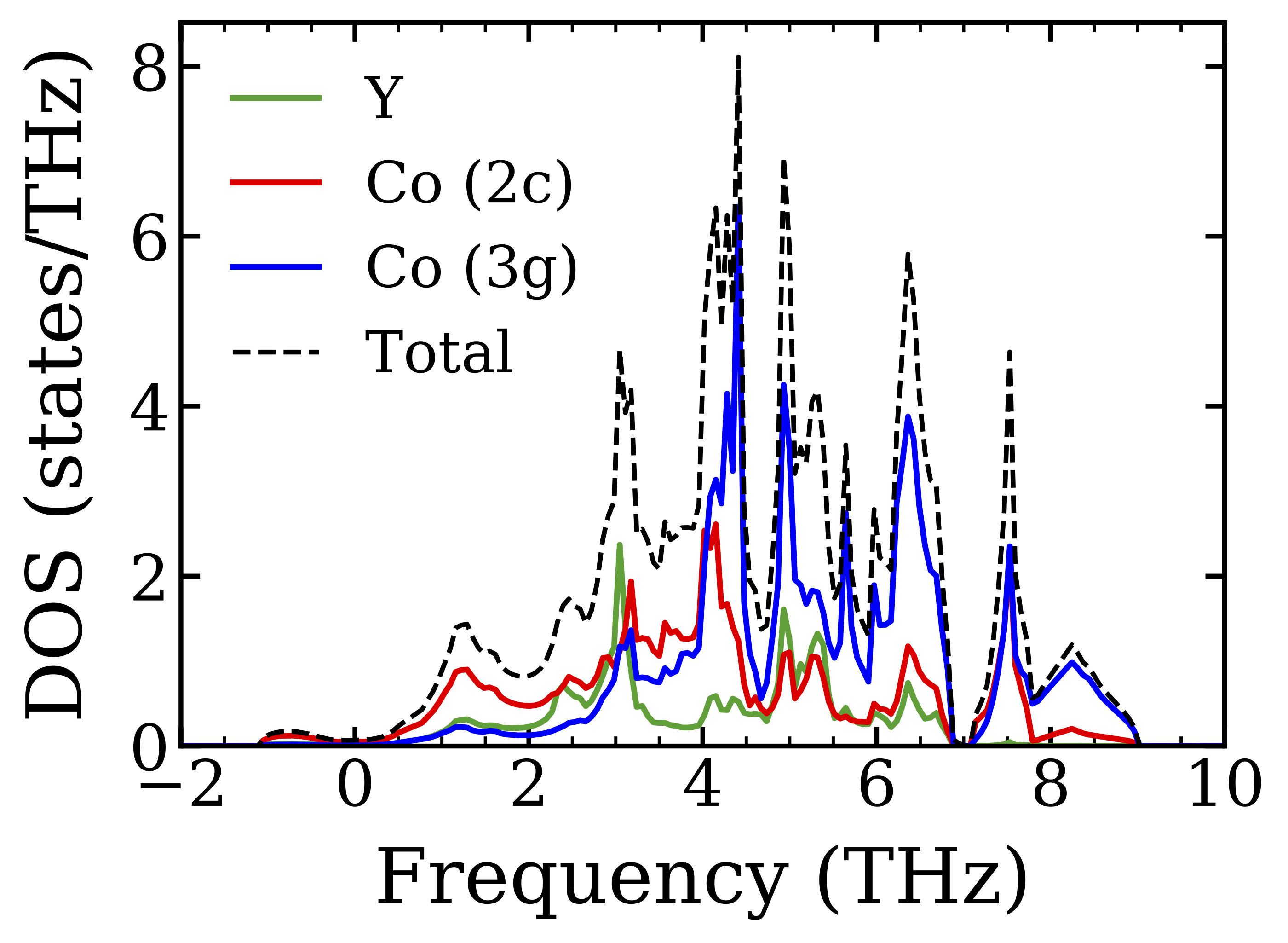}{0.33\textwidth} &
\fig{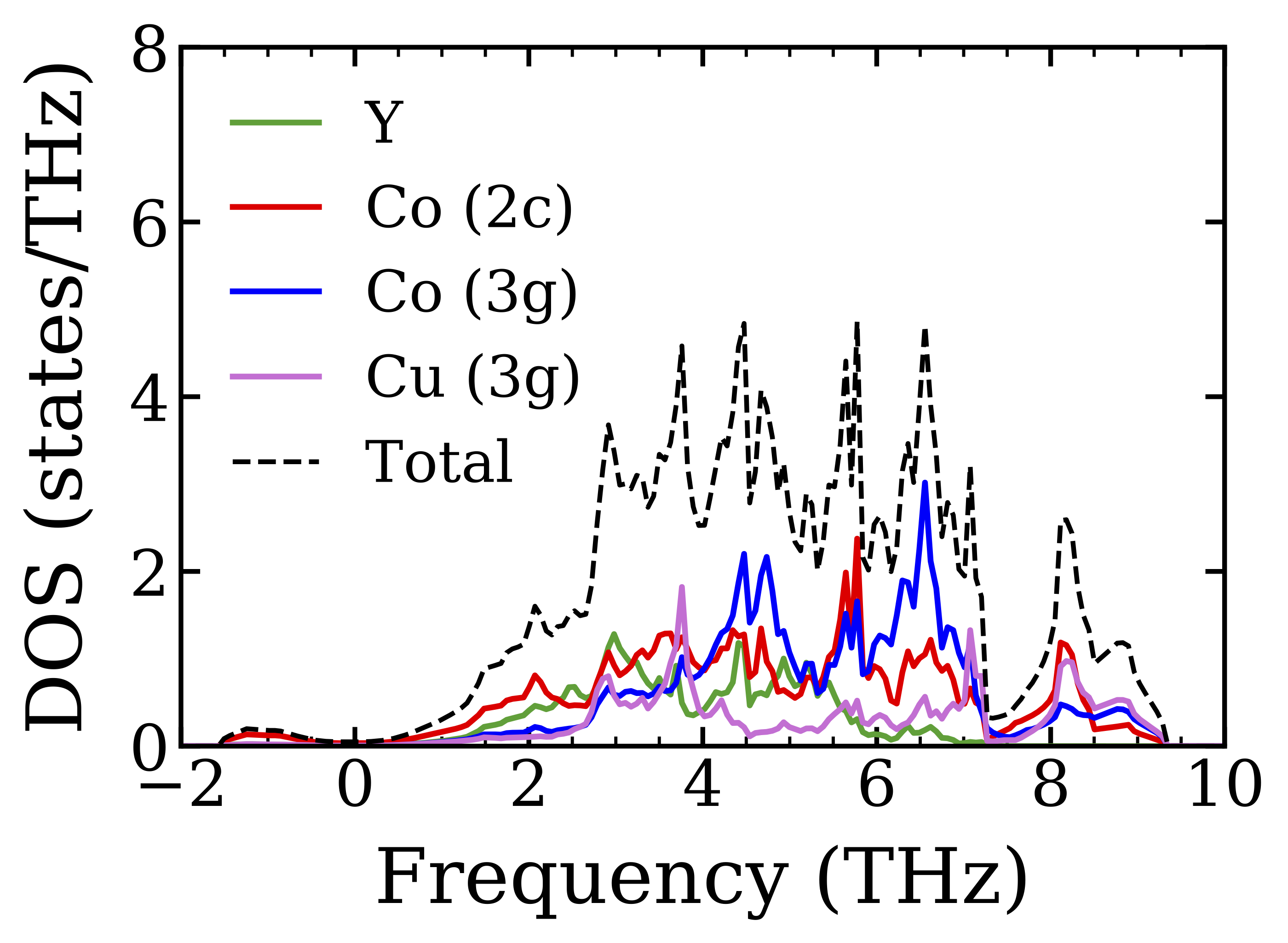}{0.33\textwidth} &
\fig{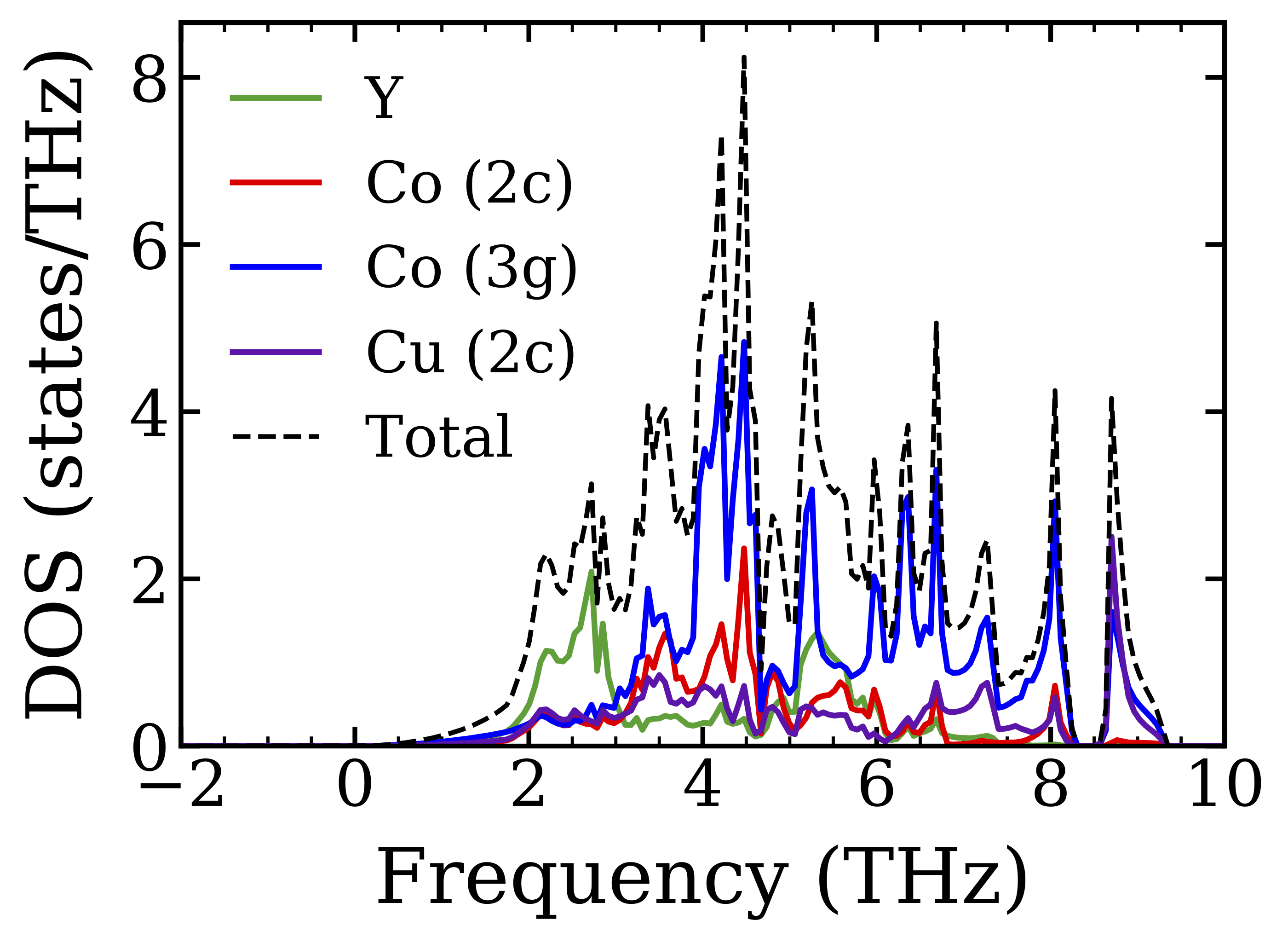}{0.33\textwidth} \\
(A) YCo$_5$ & (B) YCo$_4$Cu (3g) & (C) YCo$_4$Cu (2c) \\
\end{tabular}
\caption{Phonon dispersions of (top) and atom-projected phonon DOS (bottom) (A) YCo$_5$, (B) YCo$_4$Cu with
Cu on 3g and (C) YCo$_4$Cu with Cu on 2c.}
\label{fig:phonons1}
\end{figure*}

The phonon dispersion and atom-projected DOS of YCo$_5$ compound is shown in Fig.~\ref{fig:phonons1}. For YCo$_5$, we observe one branch with imaginary frequencies around L (along part of L--M and
along A--L--H), with a minimum of about $-1.1$~THz at L. The projected DOS shows that the weight at negative frequencies comes mainly from Co(2c), so the soft mode is predominantly a vibration of the Co atoms in the Y plane. The low-frequency region (2--5~THz) is dominated by Y, the heaviest atom, and the high-frequency region (6--9~THz) by Co.

YCu$_5$, in contrast, is dynamically stable. Its spectrum ends at about
8.5~THz, roughly 6\% below YCo$_5$, owing to the heavier Cu mass and the weaker bonding of the filled Cu $3d$ shell.

\subsection{YCo$_4$Cu with Cu on 3g and 2c}
With Cu on 3g, the soft branch persists and even becomes stronger
(see Fig.~\ref{fig:phonons1}). It is imaginary along most of
$\Gamma$--A--L and part of H--A, and the
negative-frequency weight again comes mainly from Co(2c). Cu contributes a
sharp peak near 3.7~THz and some weight at 7--9~THz. Because Cu on 3g
leaves the Co(2c) sublattice intact, it does not stabilize the lattice.

With Cu on 2c, in contrast, all frequencies are real along the whole path
and the DOS has no weight below zero; the spectrum extends to about
9.3~THz. Replacing one of the two Co(2c) atoms, which dominate the soft
mode of YCo$_5$, therefore removes the instability and makes YCo$_4$Cu
dynamically stable.

The lower panels of Fig.~\ref{fig:phonons1}  show the atom-projected phonon DOS of the two YCo$_4$Cu configurations. For Cu on 3g, the DOS extends to about $-1.5$~THz, and this negative-frequency weight is carried mainly by Co(2c), with almost none from Co(3g), confirming that the instability originates from the intact Co(2c) sublattice. Above zero, Y dominates at 2--3~THz and Co(3g) at 4--7~THz, while Cu gives a sharp peak near 3.7~THz. For Cu on 2c, the DOS vanishes below zero, and the higher (hexagonal) symmetry produces sharper peaks: Y near 2.8~THz, Co(3g) at 4.5 and 5--7~THz, and Cu(2c) mainly at 2--5~THz with a sharp feature near 8.7~THz.

\textcolor{black}{To check convergence with the supercell size, we also calculated the phonon dispersions of YCo$_5$ and YCo$_4$Cu (3g) using $4\times4\times4$ supercells (results not shown here). The results agree closely with the $2\times2\times2$ calculations: the shape of the branches and the maximum frequencies are essentially unchanged, and individual branches differ by less than about 0.3~THz. The imaginary modes stay at the same $\mathbf{q}$-points (near $L$ in YCo$_5$ and near $A$ in YCo$_4$Cu) with similar magnitudes, and no new instabilities appear. The $2\times2\times2$ supercell is therefore sufficient for the phonon properties discussed here.}

\begin{figure*}[t]
\centering
\begin{tabular}{@{}ccc@{}}
\fig{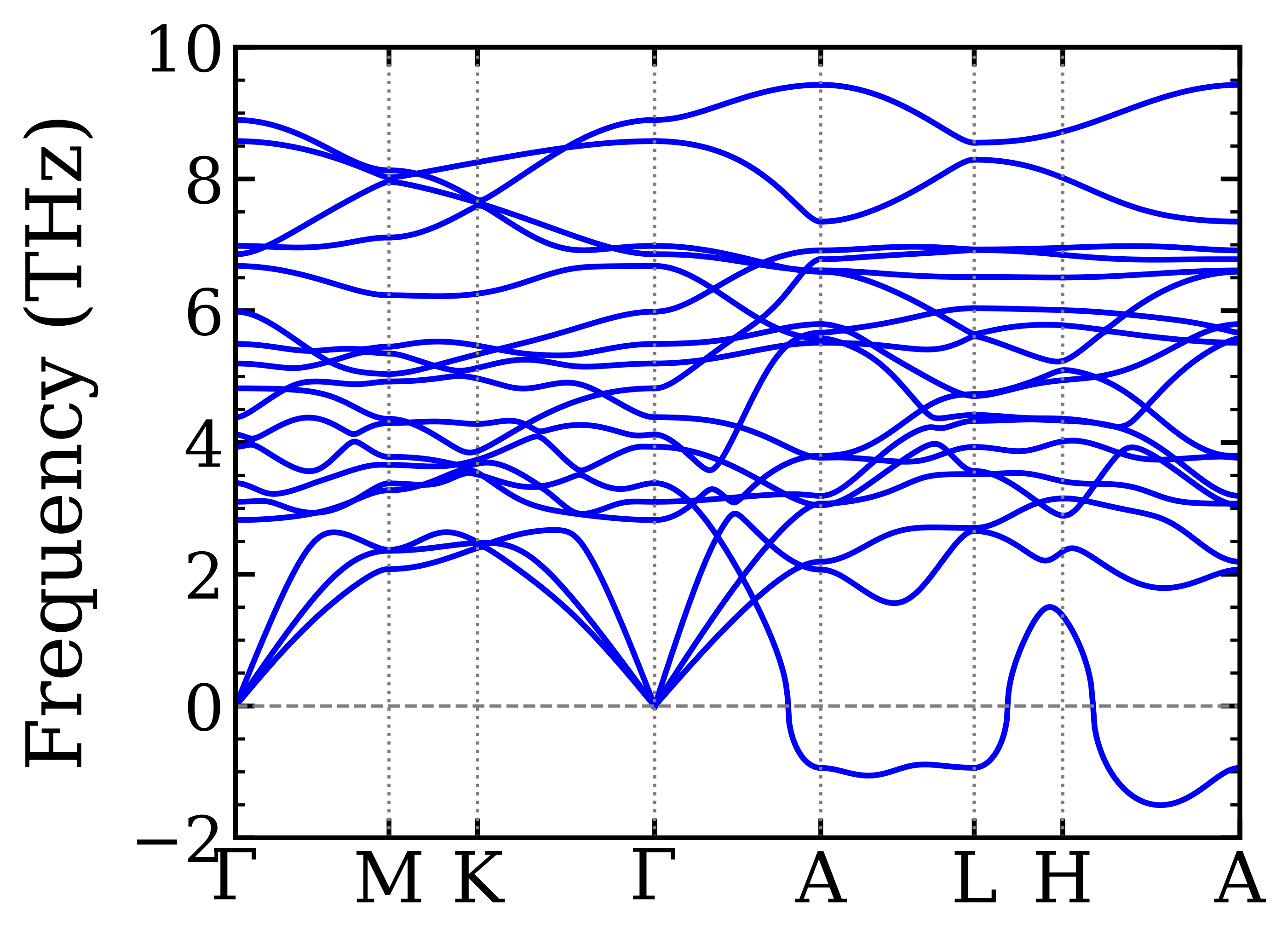}{0.33\textwidth} &
\fig{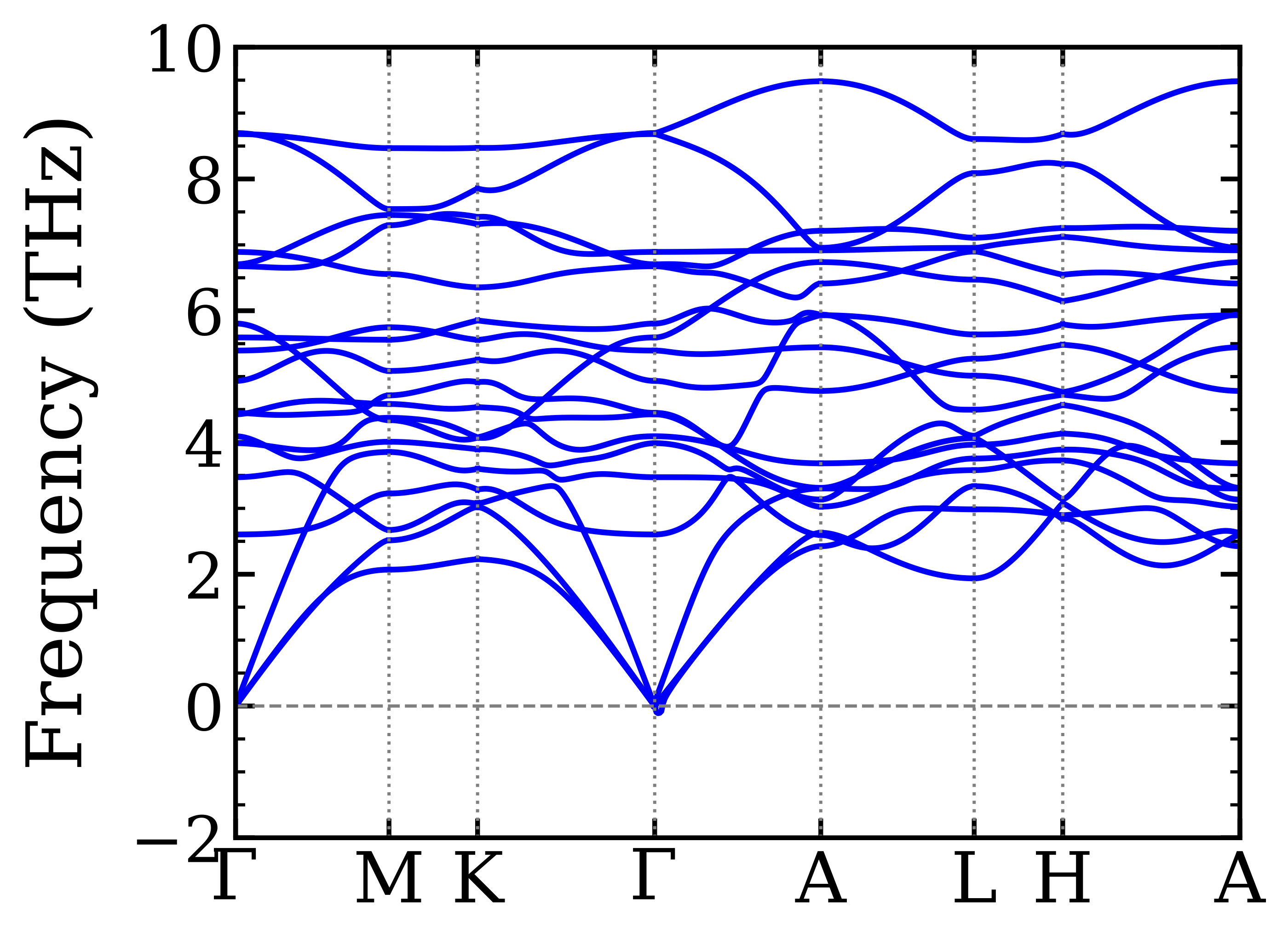}{0.33\textwidth} &
\fig{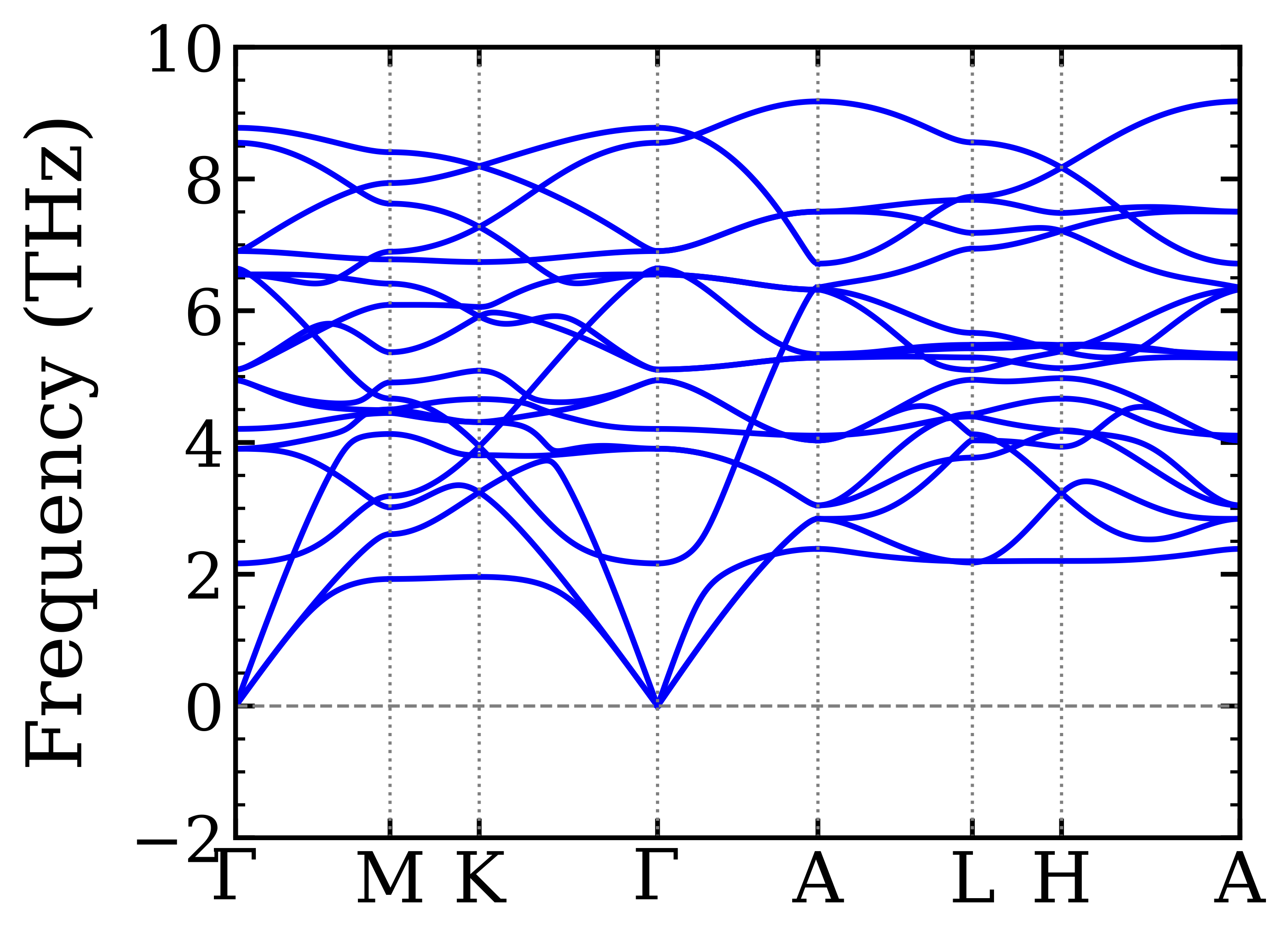}{0.33\textwidth} \\
\fig{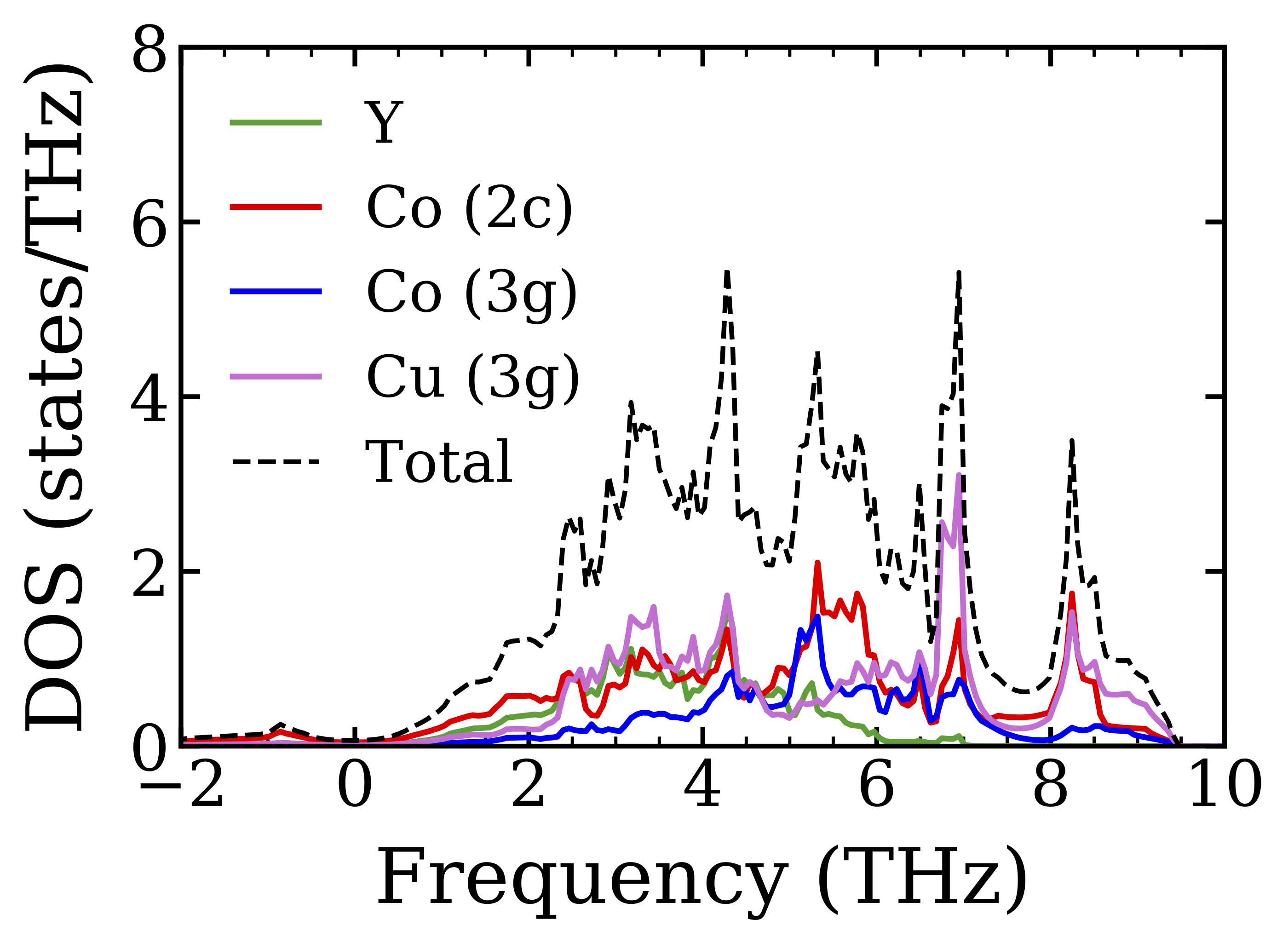}{0.33\textwidth} &
\fig{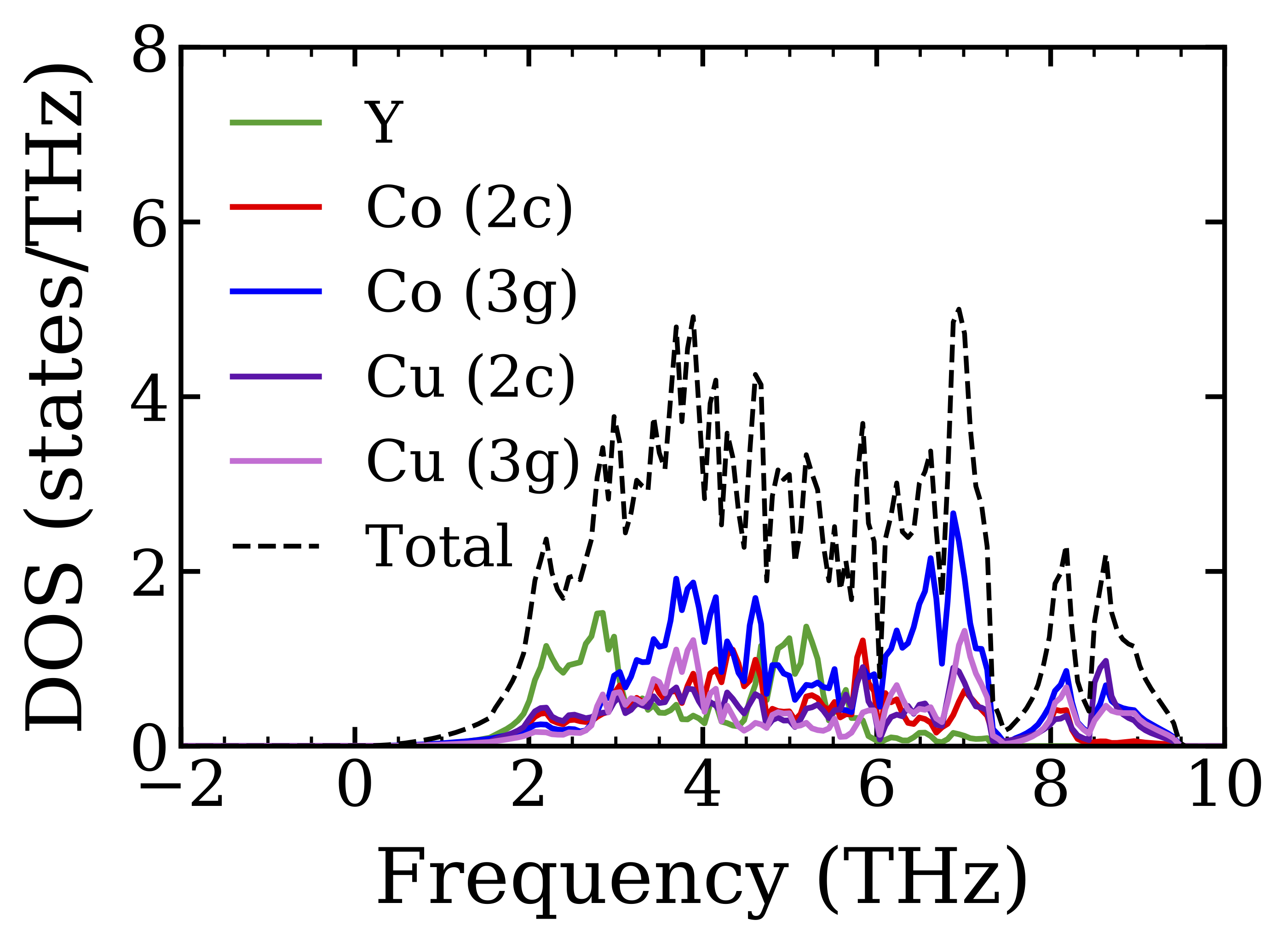}{0.33\textwidth} &
\fig{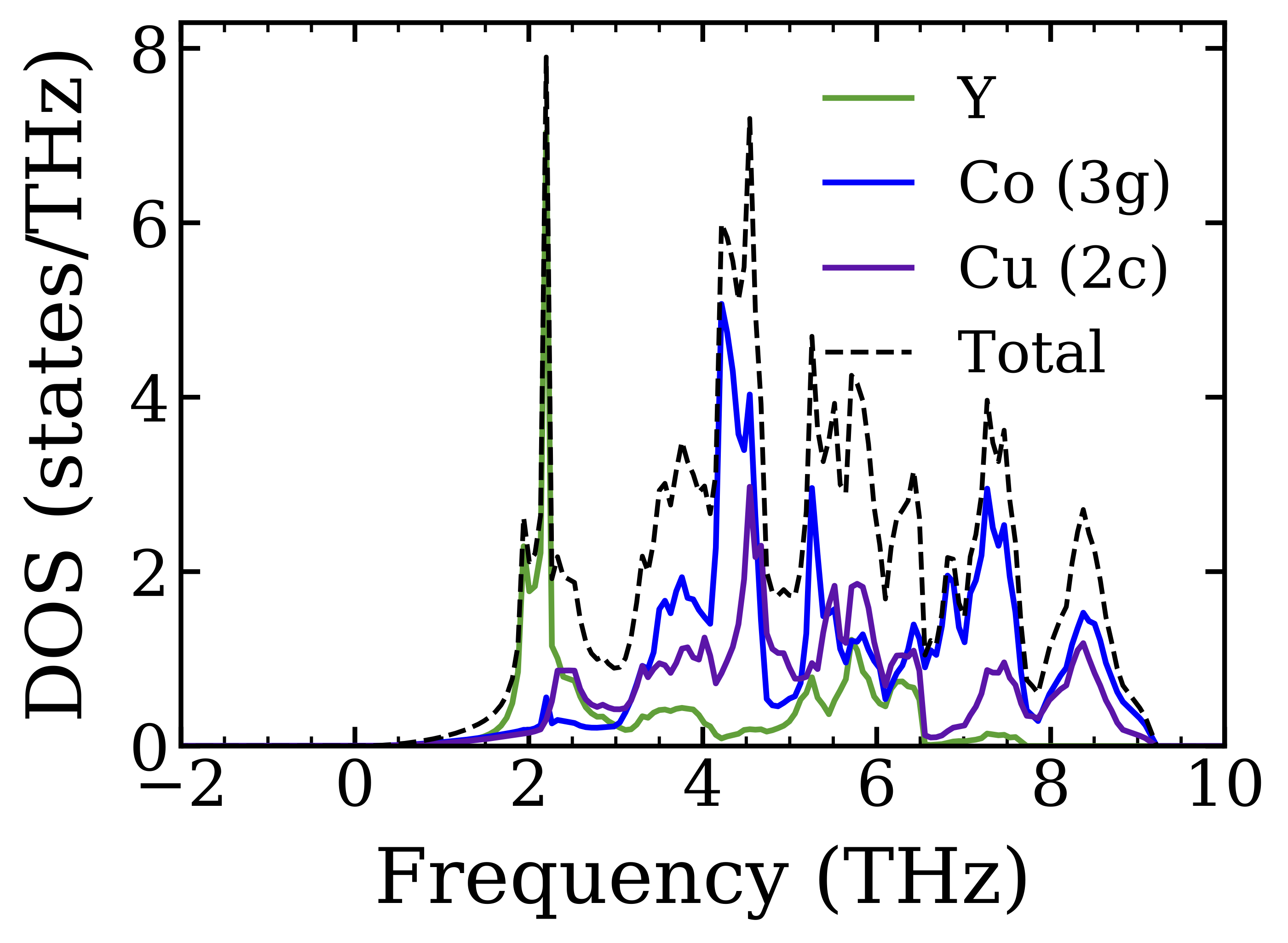}{0.33\textwidth} \\
(a) YCo$_3$Cu$_2$ (3g, 3g) & (b) YCo$_3$Cu$_2$ (2c, 3g) & (c) YCo$_3$Cu$_2$ (2c, 2c) \\
\end{tabular}
\caption{Phonon dispersions (top) and atom-projected phonon DOS (bottom) of YCo$_3$Cu$_2$ in the (a) (3g,3g), (b) (2c,3g) and (c) (2c,2c) configurations.}
\label{fig:phonons2}
\end{figure*}

\subsection{YCo$_3$Cu$_2$}

Figure~\ref{fig:phonons2} shows the phonon dispersions and
atom-projected DOS of the three YCo$_3$Cu$_2$ configurations. The (3g,3g)
configuration, which keeps both Co(2c) atoms, is dynamically unstable: one
branch is imaginary along A--L and H--A, reaching about $-1.5$~THz, and
the small negative-frequency tail in the DOS is carried mainly by Co(2c).
This is the same instability as in YCo$_5$ and YCo$_4$Cu (3g).

Both configurations with Cu on 2c are dynamically stable.
In (2c,3g), Y dominates at 2--3~THz, Co(3g) gives
the main peaks near 3.8 and 6.9~THz, and the two Cu atoms contribute
fairly uniformly between 2 and 7~THz. The (2c,2c) ground state, which has
full hexagonal symmetry and no Co(2c), is dominated by Co(3g) above
4~THz. Its most striking feature is a very sharp Y peak at about 2.2~THz
from an almost dispersionless branch, indicating weakly coupled Y atoms vibrations.

These results confirm that the Co(2c) sublattice controls the dynamical
stability: compounds with both Co(2c) atoms have imaginary modes, whereas
replacing at least one by Cu removes them. The two stable configurations,
(2c,2c) and (2c,3g), are also the lowest in energy, so both the energetic and the dynamical criteria agree well.

\subsection{Relation between dynamic instability and electronic structure}
\begin{figure*}[t]
\centering
\begin{tabular}{@{}cccc@{}}
(A) YCo$_5$ - projected DOS & 
(B) YCo$_4$Cu (3g) \\
\fig{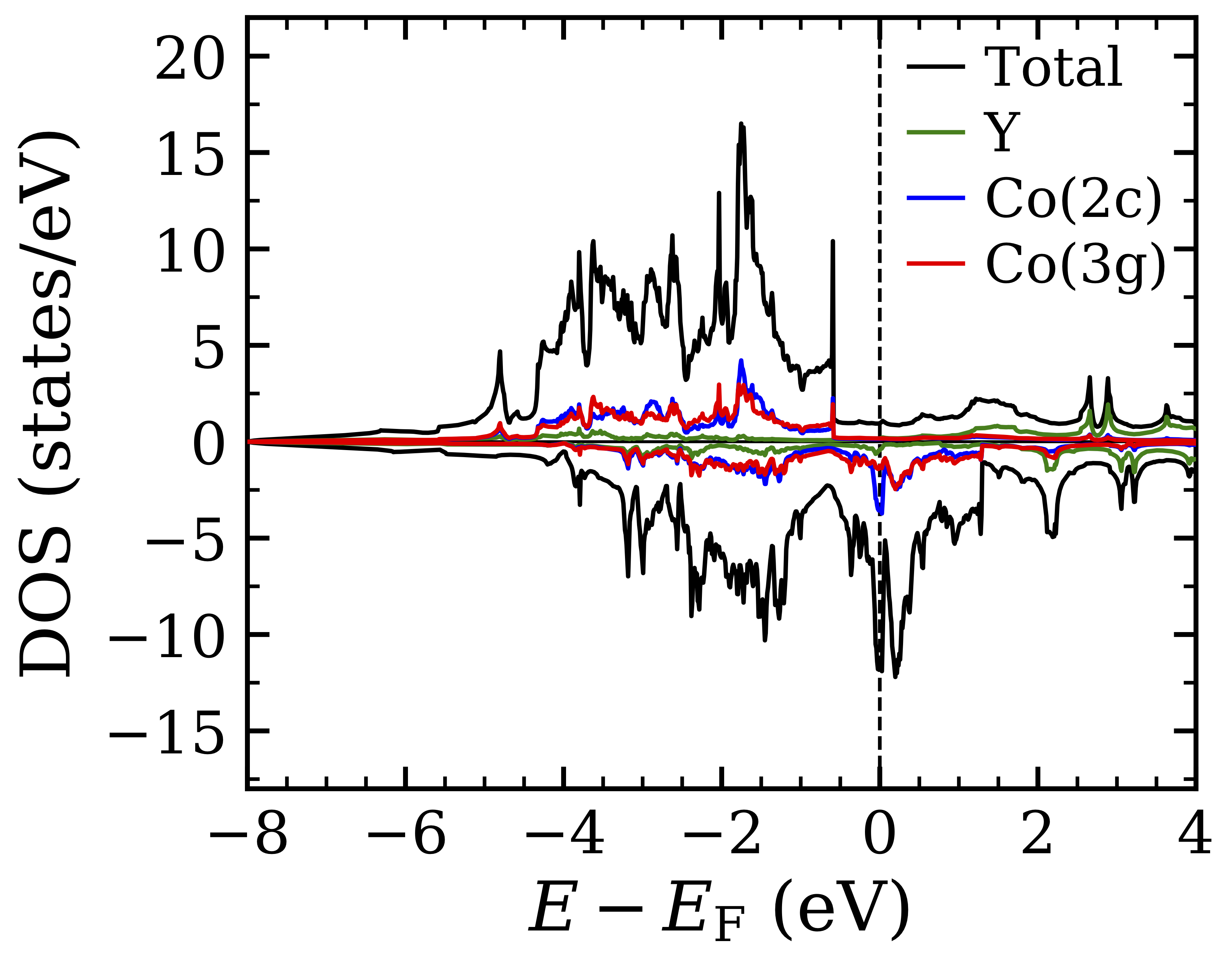}{0.50\textwidth} &
\fig{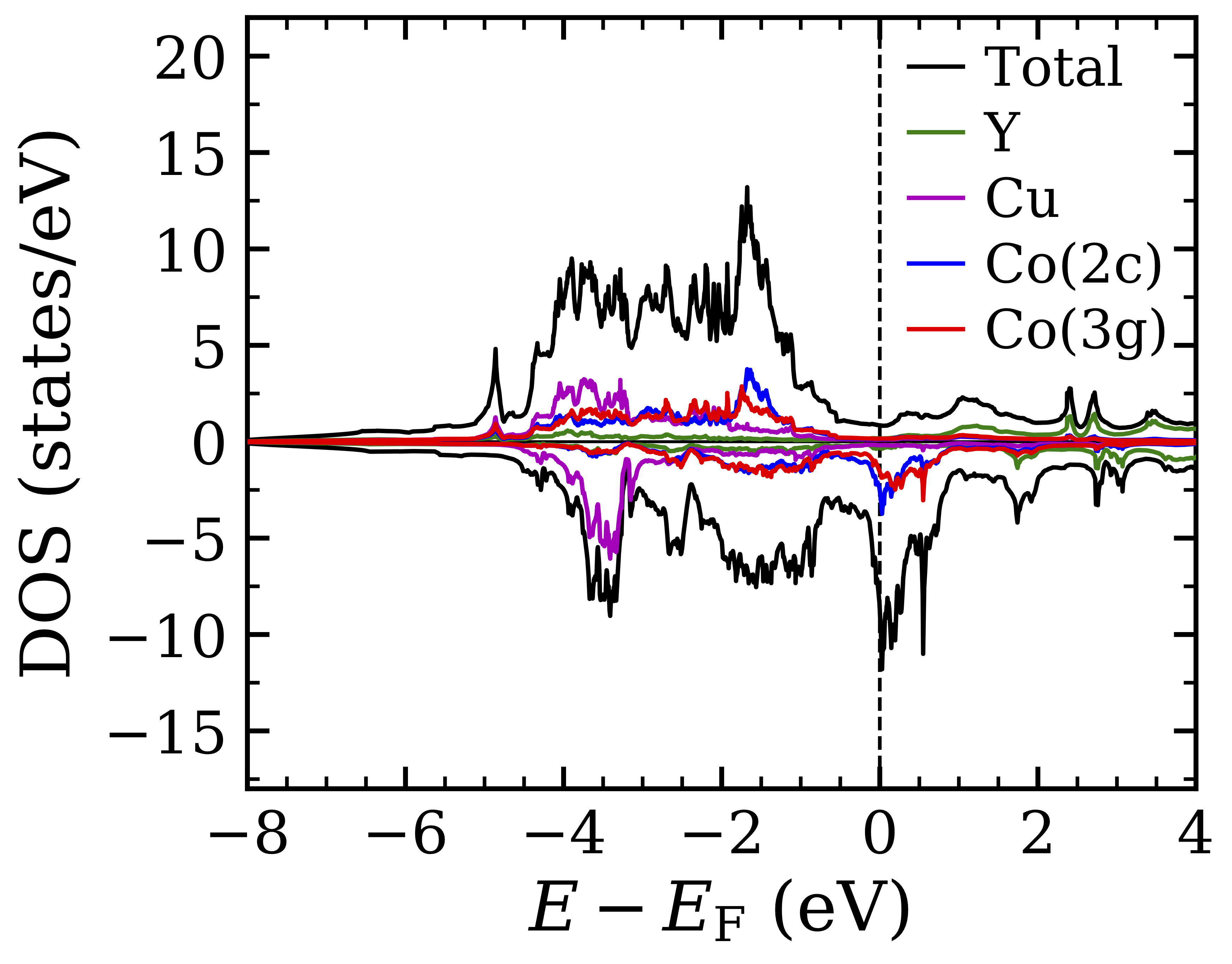}{0.50\textwidth} \\
(C) YCo$_4$Cu (2c) & (D) YCo$_3$Cu$_2$ (2c-2c)\\
\fig{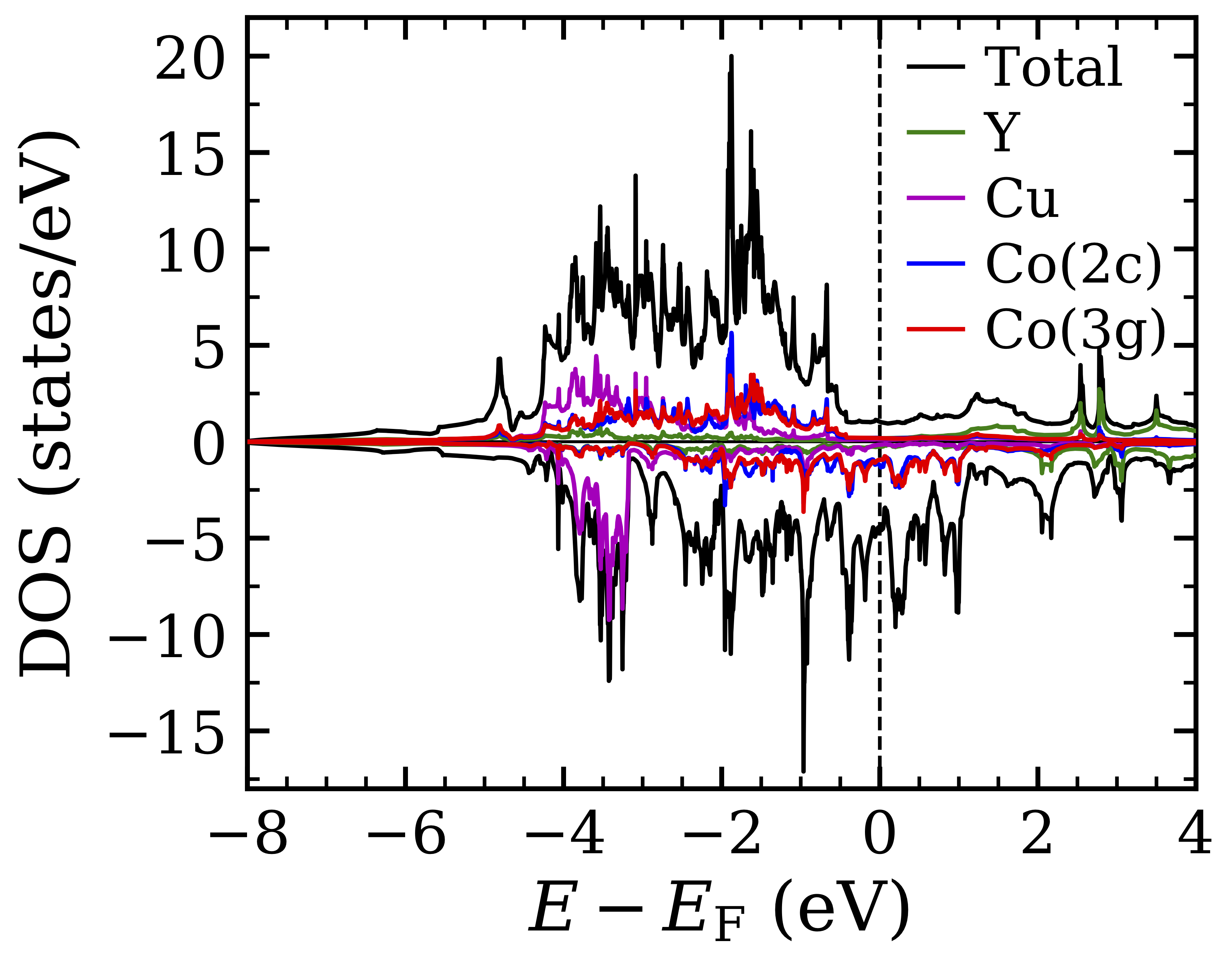}{0.50\textwidth} &
\fig{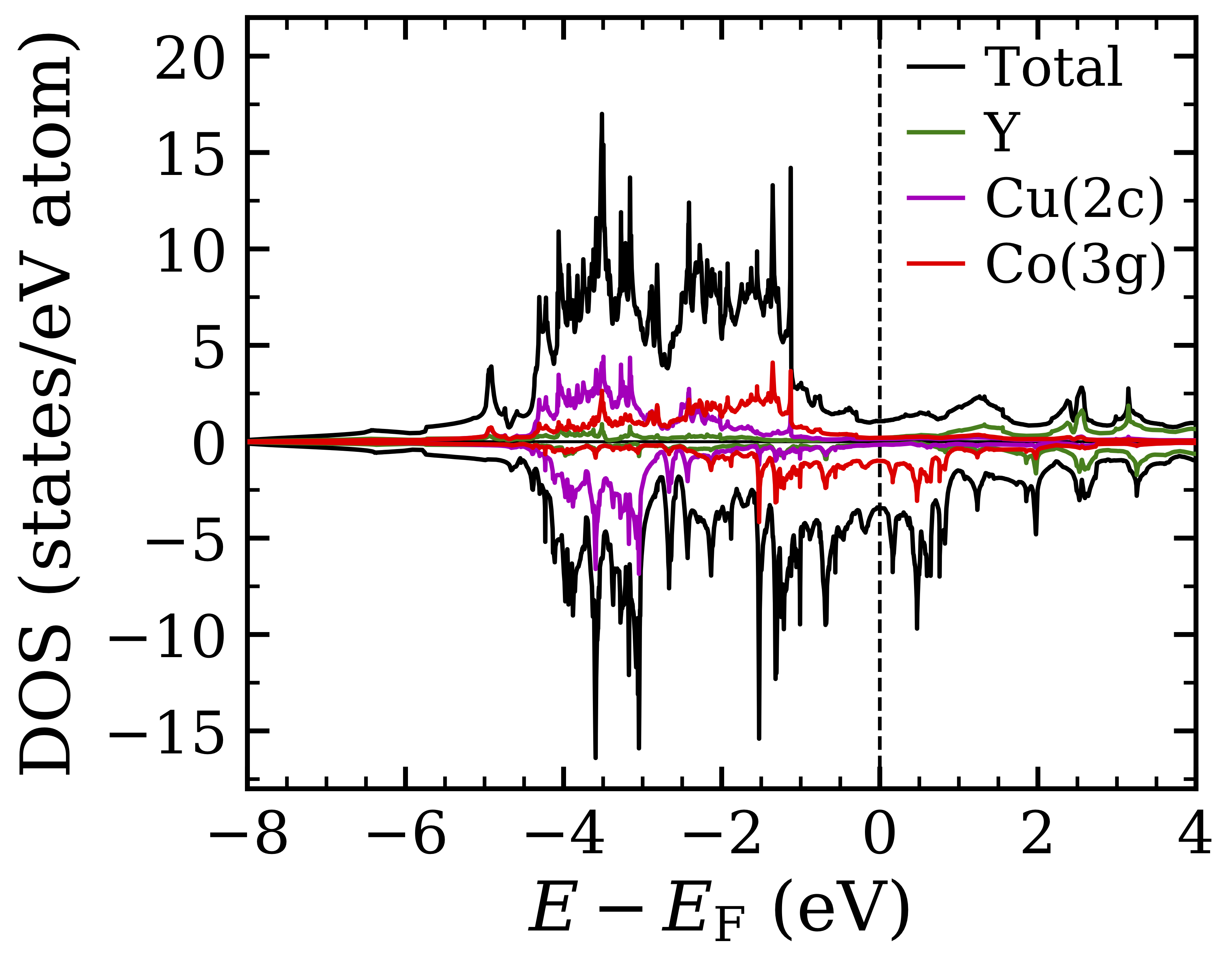}{0.50\textwidth} \\
\end{tabular}
\caption{Total and the atom projected DOS (1/eV):
(A) YCo$_5$, (B) YCo$_4$Cu (3g) (C) YCo$_4$Cu (2c) (D) YCo$_3$Cu$_2$ (2c-2c).}
\label{fig:DOS_YCo5}
\end{figure*}

For YCo$_5$,  the soft mode at the L point involves the in-plane displacements of Co (2c) atoms that break the sixfold rotational symmetry in the honeycomb layer. The phonon instability
can be related to the specific features of the projected density of 
states (pDOS) shown in Figure~\ref{fig:DOS_YCo5}A. The main contribution to the total DOS at the $E_F$ comes from the anti-bonding spin-minority states of Co (2c) atoms. Further analysis shows that these states are mainly of the 3$d$-$xy$ and $x^2-y^2$ orbital characters.  

Detailed structural analyses of YCo$_5$ using X-ray diffraction (XRD)
have so far been reported only at room temperature. Therefore, a
lower-symmetry phase of pristine YCo$_5$ may exist at low temperatures
but remain undiscovered. Should a structural phase transition occur, it
would be second order, as no anomaly has been observed in the lattice
parameters down to $5\,\mathrm{K}$~\cite{andreev1995thermal}. The XRD
patterns of the $P6/mmm$ and $Imma$ phases differ
noticeably~\cite{Xing2023}. Hence, the presence or absence of the
lower-symmetry phase can be readily tested by low-temperature XRD
measurements on pristine YCo$_5$.

When the one Co (2c) atom is substituted by the Cu atom, the DOS($E_F$) is substantially reduced (see Figure~\ref{fig:DOS_YCo5}C). In contrast, no such change in the DOS($E_F$) occurs when the Cu atom substitutes the Co atom in the (3g) position (see Figure~\ref{fig:DOS_YCo5}B). When both the Co (2c) atoms in the unit cell are substituted by the Cu atoms, the DOS($E_F$) reduction
is even stronger (see Figure~\ref{fig:DOS_YCo5}D).
This goes along with disappearence of the soft phonon modes and dynamical stability of YCo$_4$Cu (2c) (Fig.~\ref{fig:phonons1}C), YCo$_3$Cu$_2$ (3g,2c) and YCo$_3$Cu$_2$ (2c,2c).

\section{Conclusion}
We show that the 2c site is the key to understanding
Cu-substituted YCo$_5$. Cu not only prefers this site energetically but,
by occupying it, also removes the lattice instability of the parent
compound. The two effects point the same way, so the configurations that
are favored thermodynamically are also the ones that are dynamically
stable. This links the L-point instability of YCo$_5$ directly to the
Co(2c) sublattice and is consistent with the earlier finding that the
instability is suppressed by changes in the Co(2c) electronic
states~\cite{Xing2022}.

Our thermodynamic results agree qualitatively with the earlier LAPW and LMTO-ASA study of Gabay
\textit{et al.}\cite{Gabay2005MagneticSA}: for the magnetic state we find, as they did, positive mixing
energies for all intermediate compositions and a preference of Cu for the $2c$ site.  The
dynamical-stability criterion adds a new argument for the $2c$ site, since the $3g$ configurations
remain unstable.

The results also have practical consequences. The positive mixing
energies imply that Cu-substituted YCo$_5$ is stable only as a
high-temperature solid solution and will tend to segregate into Co-rich
and Cu-rich regions on slow cooling, similar to the Cu-rich cell-boundary
phase in Sm$_2$(Co,Fe,Cu,Zr)$_{17}$ magnets. Because the (2c,3g)
configuration lies close in energy to the ground state, some Cu may also
occupy 3g sites in samples quenched from high temperature. 
Gabay \textit{et al.}\ proposed that the coercivity increase in Sm(Co,Cu)$_5$ on
annealing below the Curie temperature may be due to a reordering of Co and Cu, i.e.\ a change of
the preferred site occupancy, rather than to phase separation.~\cite{Gabay2005MagneticSA} Our finding that
Cu ordering on $2c$ is energetically favored and also stabilizes the lattice is compatible with this
picture, although the present calculations are for Y and do not address coercivity.
Site-resolved
probes such as neutron diffraction or $^{59}$Co NMR could test these
predictions.
 
\begin{acknowledgments}
We acknowledge the financial support 
provided by the Czech Science Foundation (GACR) Grant
No. 24-11992S. Computational resources were provided by 
the e-INFRA CZ project (ID:90254), supported by the Ministry of Education,
Youth and Sports of the Czech Republic.
\end{acknowledgments}


 \bibliography{reference}  
	
\end{document}